\documentclass{article}
\usepackage[a4paper,margin=3cm]{geometry}
\usepackage{listings}
\usepackage{amsfonts, amssymb, amsthm, bm}
\usepackage{float}
\usepackage{mathtools}
\usepackage[english]{babel}
\usepackage{tikz}
\usetikzlibrary{positioning, automata, arrows.meta, decorations.pathmorphing}
\usepackage[ruled,vlined,algosection,norelsize,\languagename]{algorithm2e}
\usepackage{bussproofs,stackengine,graphicx}
\usepackage{tikz,float}
\usetikzlibrary{shapes.geometric, arrows, positioning}
\usepackage{makecell,diagbox} 
\usepackage{amsthm, amsmath, amsfonts, amssymb}
\usepackage[colorlinks=true, allcolors=blue]{hyperref}
\newcommand{\eps}{\epsilon}
\newcommand{\lam}{\lambda}

\newcommand{\To}{\Rightarrow}
\newcommand{\BSI}{\Sigma_\ms{W}^\ms{b}\text{-}\ms{mI}_\ms{W}}
\newcommand{\BTI}{\Sigma_\ms{W}^\ms{b}\text{-}\ms{mTI}_\ms{W}}

\newcommand{\rhdd}{\blacktriangleright}
\newcommand{\bff}[1]{\textbf{#1}}
 
\newcommand{\pair}[1]{\langle #1 \rangle} 
\renewcommand{\tt}[1]{\texttt{#1}}
\newcommand{\bb}[1]{\mathbb{#1}}
\renewcommand{\cal}[1]{\mathcal{#1}}
\newcommand{\ov}[1]{\overline{#1}}

\newcommand{\ms}[1]{\mathsf{#1}}
\newcommand{\comp}[1]{\ms{Comp(#1)}}
\theoremstyle{definition}
\newtheorem{thm}{Theorem}[section]
\newtheorem{defn}[thm]{Definition}
\newtheorem{prop}[thm]{Proposition}
\newtheorem{rmrk}[thm]{Remark}
\newtheorem{lemm}[thm]{Lemma}

\begin{document}
\title{Positive applicative theories}
\author{Eduardo Skapinakis\\
{\small eduardo.skapinakis@uni-tuebingen.de}\\
{\small Carl Friedrich von Weizs{\"a}cker Zentrum, Universit{\"a}t T{\"u}bingen}\\
{\small Center for Mathematics and Applications (NOVA Math), NOVA FCT}
}
\maketitle
\begin{abstract}
We introduce proof-theoretic characterizations of the positive (also called monotone) classes \bff{posP} and \bff{mPSPACE}.
The first contains the sets that can be decided in polynomial time without the use of ``negative operations''. The second, the monotone sets that can be decided in polynomial space.
Unlike their non-monotone counterparts, it is known that $\bff{posP}\subsetneq\bff{mPSPACE}$, a separation which we wish to study in the context of logic and proof theory.\\[0.1cm]
\end{abstract}
\tableofcontents
\newpage
\section{Introduction}
Suppose one has a formal language $\cal{L}$, expressive enough to write, for each partial recursive function $F$, a term $f$ representing it.
Suppose further that one defines, on top of $\cal{L}$, a first order theory {\sf T}, with classical logic and certain extra non-logical axioms.
A natural question to ask is:
\vspace{-0.1cm}
\begin{quote}
\textbf{Q:} For which terms $f$, can {\sf T} prove that $f$ represents a \textit{total} function?
\end{quote}
\vspace{-0.1cm}
The answer depends, of course, on the axioms of {\sf T}.
If {\sf T} can prove the totality of exactly those terms, which represent functions that can be computed in a complexity class \bff{C}, then we say that {\sf T} characterizes \bff{C}. In other words, {\sf T} gives a \textit{proof-theoretic} characterization of \bff{C}.
Ideally, this characterization reveals something interesting about the computational resources involved in mathematical proofs in {\sf T}.
In this paper we give such characterizations for two positive classes, \bff{posP} and \bff{mPSPACE}, in the context of applicative theories.

Applicative theories were originally introduced by Feferman to provide logical foundations for Bishop-style constructive mathematics~\cite{feferman:75,feferman:79}, but turn out to have an elegant connection to classes of computational complexity, when considered with restricted forms of induction axioms.
Since the initial applicative-theoretic characterization of \bff{FP} given in \cite{strahm:97,cantini:02,strahm:03}, many applicative theories have been introduced which characterize a variety of complexity classes, from small circuit classes \cite{eberhard:15,antonelli:26}, to the polynomial time hierarchy \cite{kahle:11,ertel:26} and polynomial space \cite{calamai:08} (an overview of the developments up to $2010$ is given in \cite{strahm:10}).

The intuitive idea behind these characterizations is that one can reinterpret an equation of the form $F(x+1) = H(F(x))$ as the implication $F(x) = z \to F(x+1) = H(z)$.
Since the underlying language of these applicative theories is expressive enough to represent any recursive function, there are terms $f$ and $h$ representing $F$ and $H$.
Then, letting $A(x,z)$ be the atomic formula $fx=z$, the previous implication can be seen as an induction step of the form $A(x,z) \to A(x+1,hz)$, which suggest an induction axiom capturing the recursive-theoretic definition of $F$.

In this paper we give the first proof-theoretic characterization of the classes \bff{posP} and \bff{mPSPACE}.\footnote{For work on bringing notions of monotone/positive complexity into logic and proof theory see e.g., \cite{ajtai:87,stewart:94,das:16,das:25}.}
The study of these classes originates in circuit complexity, where Andreev \cite{andreev:85} and Razborov \cite{razborov:85,razborov:85b} proved the first super-polynomial lower bounds on the size of \textit{monotone circuits} (Boolean circuits where $\neg$ gates are not allowed) computing monotone functions. 
For example, there is no polynomial size monotone circuit family that can compute \tt{MATCHING} \cite{razborov:85,razborov:85b}.
These results spawned a variety of lower bounds on the \textit{size} and \textit{depth} of monotone circuits computing monotone functions (see e.g., \cite{alon:87,tardos:88,karchmer:88,raz:92,cavalar:26}), which correspond to separations of complexity classes which, in the non-monotone world, are also believed to be different.

Lower bounds in \textit{monotone complexity} have been arrived at by studying circuits, but this is not the only setting where monotonicity restrictions have been considered.
Indeed, a line of research initiated by Grigni and Sipser \cite{grigni:92} and further developed in \cite{lautemann:96,lautemann:98,das:18,skapinakis:26,skapinakis:26b} has yielded a variety of computation models characterizing positive classes. 
However, no proof-theoretic characterization of monotone classes has so far been obtained. This is the goal of the current paper.

We characterize the classes \bff{posP} and \bff{mPSPACE} as the class of Boolean functions whose totality can be proven in the applicative theories {\sf posPT} and {\sf mPST}, introduced below.
From the lower bounds mentioned above, it follows that ${\sf posPT} \subsetneq {\sf mPST}$.

The \textit{positivity} or \textit{monotonicity} of their computational power is not achieved through restrictions on the underlying logic of the theories, but rather on the conditions under which one can prove that certain terms correspond to numerals.

A subtle issue is precisely how numerals can be defined. Intuitively, positive/monotone computation requires an operation not to do a case distinction on the bits being read, which, if one is not careful, makes a simple operation as concatenation not definable: the usual recursive definition $x*(yi)=S_i(x*y)$ requires a distinction on whether to call $S_0$ or $S_1$, a non-monotone operation. Das and Oitavem \cite{das:18} avoided this problem through the introduction of \textit{meets} and \textit{joins} (see Remark \ref{rmrk:uniform_vs_our}). In the context of applicative theories, we will require indeed concatenation as a uniform operation, and will thus take a slightly different approach.

The main idea, and what distinguishes these characterizations from their non-monotone counterparts \cite{strahm:03} and \cite{calamai:08}, is that, instead of considering an induction axiom of the form $A(y)\to A(y0)\wedge A(y1)$, which yields a (non-monotone) distinction on the right-most bit of $yi$, we construct induction axioms as implications of the form $A(y)\wedge i\in\{0,1\}\to A(yi)$, where both cases $y0$ and $y1$ will be treated \textit{uniformly}.
\section{Background}
Let $\bb{W} = \{0,1\}^*$ be the set of $0$-$1$ words, $\eps,0,1,00,01,\cdots$.
Given $x\in\bb{W}$, $|x|$ denotes the number of bits of $x$ and, for $0\leq i<|x|$, $x(i)$ denotes the $i$th bit of $x$, counting from the right (so, in $\bb{N}$ notation $x = x(|x|-1)\cdots x(2)x(1)x(0)$).\footnote{This notation avoids confusing different words $x_0,x_1\in\bb{W}$ with the bits $0$ and $1$ of $x$, denoted by $x(0)$ and $x(1)$.} 
If $n\geq |x|$, $x(n) := \eps$.
We abbreviate $x_1,\dots,x_k\in\bb{W}$ with $\vec{x}\in\bb{W}^k$, and denote $(|x_1|,\dots,|x_k|)$ by $|\vec{x}|$.

The notion of monotonicity considered here is the following:

\begin{defn}
$x\preceq y$ iff $|x| = |y|$ and, for $k=0,\cdots,|x|-1$, if $x(k) = 1$, then $y(k) = 1$. 
This ordering is extended to Cartesian products of $\bb{W}$ as follows: $(x_1,\cdots,x_n)\preceq(y_1,\cdots,y_n)$ iff for all $1\leq i\leq n$, $x_i\preceq y_i$.
\end{defn}

For example, $001\preceq 101$, but $001\not\preceq 100$ and $1\not\preceq 11$.
From now on, define:

\begin{defn}\label{def:mC}
A set $A\subseteq \bb{W}$ is monotone if, whenever $x\in A$ and $x\preceq y$, $y\in A$.
A function $F:\bb{W}^n\to\bb{W}$ is \textit{monotone} if, whenever $\vec{x}\preceq\vec{y}$, $F(\vec{x})\preceq F(\vec{y})$.
For a complexity class (of functions) $\bff{C}$, denote by $\bff{mC}$ the class of functions in $\bff{C}$ that are monotone. 
\end{defn}

We call a function Boolean if it is $0$-$1$ valued.
We will often use \bff{C} to either denote a complexity class, or the class of (Boolean) functions which are characteristic functions of sets in \bff{C}.
For instance, \bff{P} will denote either the class of sets decidable in polynomial time, or the class of its characteristic functions, which are $0$-$1$ valued.

\begin{defn}\label{def:size_invariant}
Call a function $F$ \textit{size-invariant} if, whenever $|\vec{x}|=|\vec{y}|$, $|F(\vec{x})| = |F(\vec{y})|$.
\end{defn}

\begin{rmrk}[\cite{das:18}]\label{rmrk:monotone_size_invariant}
If $F$ is monotone, then, for any $x\in\{0,1\}^k$, $0^k\preceq x$, so $F(0^k)\preceq F(x)$. In particular, $|F(0^k)| = |F(x)|$ for all $x\in\{0,1\}^k$.
Generalizing for any $k$, one obtains the following property of monotone functions: if $F$ is monotone, it is size invariant. 
\end{rmrk}

Whenever we write, e.g., $\bff{mP}$ or $\bff{mPSPACE}$, we are simply referring to the sets in \bff{P} and \bff{PSPACE}, respectively, which are monotone.\footnote{Note that $\bff{mP}\neq\bff{mPSPACE}$ iff $\bff{P}\neq\bff{PSPACE}$, since \bff{PSPACE} has complete problems that are monotone (see e.g., \cite[Section $6.2$]{skapinakis:26_on_positive}).}
A function $F$ being monotone is a semantic property, it does not depend on the machinery computing $F$.
On the other hand, monotone circuits, which only compute monotone functions, have an intrinsic monotonicity restriction: the absence of $\neg$ gates. 
This restriction makes the computation itself be monotone, not just the function being computed.
To distinguish these two notions we reserve the word \textit{monotone} for the semantic level, and say that a function is \textit{positive}, if it can be computed by a restricted model of computation, where negative operations are disallowed.

\begin{rmrk}
The definition of ``disallowing negative operations'' depends on the concrete model being considered, which may yield different candidates for definition \bff{posC}. In the case of \bff{posP}, many models can be shown to be equivalent \cite{lautemann:96,lautemann:98,das:18}.
\end{rmrk}

Regarding nondeterministic classes, there are natural ways of defining \bff{posNP} which may either yield \bff{mNP} or $\bff{posP}\subsetneq\bff{mNP}$ (see \cite{grigni:92,skapinakis:26}), but we will not have to worry about these subtleties. 
We will characterize \bff{posP}, which is a robust class with many equivalent definitions, and \bff{mPSPACE}, the semantic class. 
For the latter we will construct a function algebra inspired in \cite{oitavem:08,skapinakis:26}, where no negative functions are present. 
It serves therefore as another suitable definition of \bff{posPSPACE}, for which one obtains $\bff{posPSPACE} = \bff{mPSPACE}$.

Regarding \bff{posP}, we will take it defined as:
\begin{defn}
\bff{posP} consists of the sets decidable by \bff{P}-uniform monotone circuit families.
\end{defn}
\section{Recursion-theoretic characterizations}\label{sec:pspace_characterization}
For background in function algebras see \cite{clote:99}.
Given a set of initial functions ${\cal I}$ and operators $\cal{O}$, we use $[{\cal I};\cal{O}]$ to represent the closure of ${\cal I}$ under the operators in $\cal{O}$.
$[{\cal I};\cal{O}]$ is called a \textit{function algebra}.

We write $\cal{C} = \bff{FC}$ to denote that the functions of $\bff{FC}$ are precisely the functions which can be represented by terms in $\cal{C}$.
We write $\cal{C}\equiv \bff{C}$ to denote that the Boolean functions of $\cal{C}$ are precisely the characteristic functions of sets in $\bff{C}$. 

\begin{defn}
Let $m\cal{I}$ denote the following class of functions:\footnote{Here, $\oplus$ is used to denote concatenation. By convention, $\min(\eps,\eps) = \max(\eps,\eps)=\eps$ and $\min(\eps,i)=\min(i,\eps) = 0$ and $\max(\eps,i)=\max(i,\eps) = i$, for $i\in\{0,1\}$. Thus, for example, $110\wedge 101 = 100$, $110\wedge 01 = 00$ and $110\vee 01 = 111$. }
\begin{align*}
    &\eps, \,\,S_i(x) = xi,\quad i=0,1&\text{ (empty word and successors)}&\\
    &\pi_j^n(x_1,\dots,x_n) = x_j,\quad1\leq j\leq n&\text{ (projections)}&\\
    &P(\eps) = \eps\qquad P(xi)=x,\quad i=0,1&\text{ (predecessor)}&\\
    &\wedge(x,y) = \bigoplus_{k=\min(|x|,|y|)-1}^{0}\min(x(k), y(k))&\text{ (meets)}&\\
    &\vee(x,y) = \bigoplus_{k=\max(|x|,|y|)-1}^{0}\max(x(k), y(k))&\text{ (joins)}&\\
    &x\#y = 1^{|x|\cdot |y|}&\text{ (smash)}&
\end{align*}
\end{defn}

Define the following operators:

\begin{defn}\label{def:operators}
$F$ is defined by \emph{composition} from $H$ and $\vec{G}$, written $F = {\sf COMP}[H,\vec{G}]$, if $F(\vec{x}) = H(\vec{G}(\vec{x}))$.

$F$ is defined by \emph{bounded recursion on notation} from $G,H$ and $K$, written $F = {\sf BRN}[G,H,K]$, if $|F(y,\vec{x})|\leq |K(y,\vec{x})|$ for all $y,\vec{x}$ and:
\begin{align*}
    &F(\epsilon,\vec{x}) = G(\vec{x})&\\
    &F(yi,\vec{x}) = H(yi,\vec{x}, F(y, \vec{x})),\,\, i \in \{0,1\}&
\end{align*}
\end{defn}
\subsection{A characterization of \bff{posP}}\label{sec:posP_recursion}
First, we start by recalling a characterization of \bff{posP}.

\begin{thm}[\cite{das:18}]
Let $m\cal{C}:= [m\cal{I};{\sf COMP},{\sf BRN}]$.
Then, $m\cal{C} \equiv \bff{posP}$.    
\end{thm}

\begin{rmrk}\label{rmrk:uniform_vs_our}
In \cite{das:18}, the scheme considered, termed {\sf uBRN}, has actually a recursion step of the form $F(yi,\vec{x}) = H(y,i,\vec{x}, F(y, \vec{x}))$, where $i$ is given to $H$ as an extra parameter.
This change is harmless. For example, taking $H'(z,\vec{x}, w):= H(P(z),z\wedge 1,\vec{x},w)$, we have that the function $F$ defined by our {\sf BRN} from $H'$ satisfies:
\begin{align*}
    &F(yi,\vec{x}) = H'(yi,\vec{x}, F(y,\vec{x})) = H(P(yi),(yi)\wedge 1,\vec{x},F(y,\vec{x})) = H(y,i,\vec{x},F(y,\vec{x})) &
\end{align*}
so {\sf uBRN} can be simulated by {\sf BRN}. The other direction is also simple, by noticing that $(y,i)\mapsto yi$ can be computed in $m\cal{C}$ as $S(y,i) = S_0(y)\vee i$.
\end{rmrk}

Before moving on, we recall two useful results.

\begin{prop}[\cite{das:18}]\label{prop:distinction_length}
The function $C_\eps(x,y,z)$, defined as $C_\eps(\eps,y,z) = y$, $C_\eps(xi,y,z) = z$, is in $m\cal{C}$.
\end{prop}

This states that a case distinction on the length of the input is doable by a positive machine. The proof is simple, since this conditional is just a particular case of a definition by recursion. Note that, on the contrary, the conditional function which distinguishes if the input ends in $0$ or $1$ is not in $m\cal{C}$ \cite{das:18}.

To encode syntax we will need pairing and unpairing functions in $m\cal{C}$.
These are constructed to use the \textit{size} of the inputs as information, rather than their values. Let $(n,m) = (n+m)(n+m+1)/2 + n$ be the Cantor bijection between $\bb{N}^2$ and $\bb{N}$.
$\pair{x,y}$ returns $0^{(|x|,|y|)}\vee(x*y)$, a word of size $(|x|,|y|)$.
If $z = \pair{x,y}$, $(z)_0$ and $(z)_1$ can infer from the size of $z$ the size of the words $x$ and $y$ and thus simply project the respective bits of $\pair{x,y}$.

\begin{prop}[Pairing \cite{skapinakis:26_on_positive}]
There are $m\cal{C}$ functions $\pair{\,\cdot\,,\,\cdot\,}$, $(\,\cdot\,)_0$ and $(\,\cdot\,)_1$ such that, for all $x_0,x_1\in\bb{W}$, $(\pair{x_0,x_1})_i = x_i$, for $i\in\{0,1\}$.
\end{prop}

From now on, whenever we use the notations $\pair{\,\cdot\,,\,\cdot\,}$, $(\,\cdot\,)_0$ and $(\,\cdot\,)_1$ we will always be referring to these positive pairing and unpairing functions.
\subsection{A characterization of \bff{mPSPACE}}\label{sec:mPSPACE_recursion}
In \cite{skapinakis:26}, the above class was extended to a characterization of \bff{mNP} via a recursion scheme termed $\diamond{\sf TR}[\vee]$.
Here, we present a characterization of \bff{mPSPACE}.

First, note that, similarly to \cite{oitavem:08} (see also \cite{leivant:00}), one may attempt to characterize \bff{mPSPACE} using a form of \textit{tree recursion} ({\sf TR}) as
\begin{align*}
    &F(\eps,p,x) = G(p,x)&\\
    &F(yi,p,x) = H(yi,p,x,F(y,p0,x),F(y,p1,x))&
\end{align*}
In the non-monotone context, this recursion scheme allows one to capture alternating Turing machines \cite{kozen:81}, and therefore \bff{PSPACE} (see \cite{oitavem:08}).
However, when $G$ and $H$ are in \bff{mP}, the function obtained from this scheme is in \bff{mP} as well!

\begin{thm}\label{thm:tree_recursion_easy}
If $F$ is defined by tree recursion from Boolean functions $G,H\in\bff{mP}$, then $F\in\bff{mP}$.
\end{thm}
\begin{proof}
Let $G,H\in\bff{mP}$ and suppose that 
\begin{align*}
    &F(\eps,p,x) = G(p,x)&\\
    &F(yi,p,x) = H(yi,p,x,F(y,p0,x),F(y,p1,x))&
\end{align*}

Construct the following recursive algorithm for computing $F$:

\begin{center}
\begin{algorithm}[H]
\textbf{Input:} $z,p,x$\; 
If $z=\eps$, \Return $G(p,x)$\;
Let $y\in\bb{W}$ and $i\in\{0,1\}$ be such that $z = yi$\;
Compute $H(yi,p,x,0,0)$, $H(yi,p,x,0,1)$ and $H(yi,p,x,1,1)$\;
If the result is $000$, \Return $0$\;
If the result is $111$, \Return $1$\;
If the result is $001$, \Return $F(y,p0,x)$\;
If the result is $011$, \Return $F(y,p1,x)$\;
\caption{Computing tree recursion in polynomial time}
\end{algorithm}
\end{center}

Each call makes at most one recursive call, on an input whose first argument is one bit shorter, so the recursion on input $z$ has depth at most $|z|$. 
From here, it is simple to see that the algorithm runs in polynomial time.

The proof that the algorithm is correct is by induction, using the monotonicity of $G$, $H$ and (by induction again) $F$. Note that we already exploited their monotonicity when assuming that the result of the simulation cannot be e.g., $010$.

For $z=\eps$ the result is trivial, so suppose that the first input is $z = yi$.
Then, $F(yi,p,x) = H(yi,p,x,F(y,p0,x),F(y,p1,x))$ and we have a case distinction.
If $H(yi,p,x,1,1) = 0$, or $H(yi,p,x,0,0)=1$, then we are, respectively, in the case $000$ or $111$ and $F(yi,p,x)$ is independent of the value of $F(y,p0,x)$ and $F(y,p1,x)$.
If $H(yi,p,x,0,0) = H(yi,p,x,0,1)=0$ and $H(yi,p,x,1,1) = 1$, then $F(yi,p,x) = 1$ iff $F(y,p0,x)=1$, as, due to monotonicity, this implies that $F(y,p1,x)=1$ as well. 
Finally, if $H(yi,p,x,0,0) =0$ and $H(yi,p,x,0,1)=H(yi,p,x,1,1) = 1$, then $F(yi,p,x) = 1$ iff $F(y,p1,x)=1$.
\end{proof}

It is not obvious that the above algorithm is in \bff{posP}, as it requires a case distinction on the output of simulating $H(yi,p,x,0,0)$, $H(yi,p,x,0,1)$ and $H(yi,p,x,1,1)$. 
However, it shows that, unless $\bff{P}=\bff{PSPACE}$, the above scheme is not adequate for characterizing the class \bff{mPSPACE}.
As remarked in \cite{grigni:92,skapinakis:26}, we must introduce \textit{controlled negations}.

\begin{defn}\label{def:diamond}
Define the \bff{FP} function $\diamond :\bb{W}\to\bb{W}$ as: $\diamond(\eps) = \eps$, $\diamond(xi) = \diamond(x)* i*\neg i$, for $i\in\{0,1\}$.
Given $x\in\bb{W}$, $\diamond(x)$ is the \textit{interleaving} of $x$ with its negation.
When no confusion arises, we will simply denote $\diamond(x)$ by $\diamond x$, e.g. $\diamond 110 = 101001$.    
\end{defn}

The idea of all these characterizations is to explore the following two results:

\begin{thm}[\cite{skapinakis:26,skapinakis:26b}]\label{thm:diamond}
Let $F:\bb{W}^k\to\{0,1\}$ be a \bff{P} function. 
Then, there exists a \bff{posP} function $F':\bb{W}^k\to\{0,1\}$ such that, for all $\vec{x}\in\bb{W}^k$, $F(\vec{x})=F'(\diamond\vec{x})$.
\end{thm}

This results states that, as soon as $\diamond x$ is available, a \bff{P} function can be simulated by a \bff{posP} one. This amounts, essentially, to applying DeMorgan's laws.
On the other hand, when $\diamond $ is only available for one of the inputs, say $\diamond y$, we can, in a positive way, still compute functions which are not monotone on $y$, but on the rest of the inputs. The following is an important example:

\begin{thm}[\cite{skapinakis:26}]\label{thm:diamond_leq}
There exists a \bff{posP} function $\chi_\preceq:\bb{W}^2\to\{0,1\}$ such that, for all $x\in\bb{W}$ and $y\in\{0,1\}^{|x|}$, $\chi_\preceq(\diamond y,x) = 1$ iff $y\preceq x$.
\end{thm}

Note that $y\preceq x$ is monotone on $x$, but not on $y$: $00\preceq 01$, but $10\not\preceq 01$.

Similarly to the scheme $\diamond{\sf TR}[\vee]$ introduced in \cite{skapinakis:26}, we introduce the following variant of tree recursion:

\begin{defn}\label{def:diamon_tree}
Say that $F$ is defined by \emph{diamond bounded tree recursion on notation} from $G,H$ and $K$, written $F = \diamond{\sf TR}[G,H,K]$ if $|F(y,p,\vec{x})|\leq |K(y,p,\vec{x})|$ for all $y,p,\vec{x}$ and:
\begin{align*}
    &F(\epsilon,p,\vec{x}) = G(p,\vec{x})&\\
    &F(yi,p,\vec{x}) =  H(yi,p,\vec{x},F(y,p01,\vec{x}), F(y,p10,\vec{x})),\,\, i \in \{0,1\} &
\end{align*}
\end{defn}

Note that, explicitly, no negative operations are used in $\diamond{\sf TR}$. Yet, in each recursion step the variable $p$ is extended with $01$, in the left branch, and $10$, in the right one (respectively, $\diamond0$ and $\diamond 1$). Thinking of Turing machines, this recursion scheme represents, essentially, a Turing machine which can non-deterministically write a word $\diamond p$ on its work tape, and perform monotone operations on it.

Define the following function algebra:

\begin{defn}\label{def:mS_algebra}
$m\cal{PS} := [m\cal{I}; {\sf COMP},\diamond{\sf TR}]$.
\end{defn}

Then:

\begin{thm}\label{thm:mpspace_characterization}
$m\cal{PS} \equiv \bff{mPSPACE}$
\end{thm}
\begin{proof}  
``$\Rightarrow$''\\
From Oitavem \cite{oitavem:08}, $m\cal{PS} = [m\cal{I};{\sf COMP},\diamond{\sf TR}] \subseteq \bff{FPSPACE}$, as $\diamond$ is irrelevant in the non-monotone context.
Moreover, all functions in $[m\cal{I};{\sf COMP},\diamond{\sf TR}]$ are monotone (this is simple to prove by induction), whence $m\cal{PS}\subseteq \bff{mFPSPACE}$.
In particular, the Boolean functions of $m\cal{PS}$ are at most in \bff{mPSPACE}.

``$\Leftarrow$''\\
Since $\diamond{\sf TR}$ generalizes {\sf BRN} (the step function may simply ignore the path variables), we have that $\bff{posP} \equiv [m\cal{I};{\sf COMP},{\sf BRN}]\subseteq m\cal{PS}$, whence any \bff{posP} functions is in $m\cal{PS}$.

Now, suppose that $A\in\bff{mPSPACE}$.
Since $\bff{PSPACE} = \bff{AP}$ \cite{kozen:81}, there is an alternating Turing machine $M$ deciding $A$ in polynomial time.
We may assume that there is some monotone polynomial $q$ such that $M$ starts its computation on $x$ by alternating $q(|x|)$ times between existential and universal quantifiers, each time guessing $q(|x|)$ bits, and then runs a polynomial time function on $x$ and the guessed bits $z$, say $G(x,z)$.

Since $A$ is monotone, $x\in A$ iff $\exists y\preceq x\,:\,y\in A$. Consider the alternating Turing machine $M'$ which, on input $x$, starts by guessing $y\in\{0,1\}^{|x|}$ (with existential states) and then operates as $M$ on input $y$, rather than on $x$, checking in the end if $y\preceq x$.
That is $M'$ follows the same alternating pattern as $M$, but computes in the leaves $y\preceq x\wedge G(y,z)$ instead of $G(x,z)$.

Let $G'\in\bff{posP}$ be such that $G'(\diamond y,\diamond z) = G(y,z)$ (Theorem \ref{thm:diamond}).
Moreover, recall that there exists a function $\chi_\preceq\in\bff{posP}$ such that $\chi_\preceq(\diamond y,x)=1$ iff $y\preceq x$ (Theorem \ref{thm:diamond_leq}).
We now have all the ingredients to capture the set $A$ in $m\cal{PS}$.

The alternation mechanism of $M'$ is represented, for each $x\in\bb{W}$, by the word $\alpha(x) = i^{q(|x|)}\cdots 0^{q(|x|)}1^{q(|x|)}1^{|x|}$ of size $|x|+q(|x|)^2$, where a $1$ represents $\exists$ and a $0$ a $\forall$ state. The value of $i$ depends on the parity of $q(|x|)$, which is a distinction on \textit{size}.\footnote{Similarly to Proposition \ref{prop:distinction_length}, it is simple to define such a case distinction in $m\cal{C}$.}

The $x\mapsto\diamond \alpha(x)$ is in $m\cal{C}\subseteq m\cal{PS}$ as well, as it is simply given by $x\mapsto (i\neg i)^{q(|x|)}\cdots (01)^{q(|x|)}(10)^{q(|x|)}(10)^{|x|}$.

Now, let $H\in m\cal{PS}$ be defined as:
\begin{align*}
    &H(y,p,x,z_1,z_2) = 
    \begin{cases}
    (p(0)\wedge z_1)\vee (p(1)\wedge z_2)   & \text{ if $|y|$ is odd}\\
    (y(0)\wedge (z_1 \wedge z_2))\vee (y(1)\wedge (z_1 \vee z_2))   & \text{ otherwise}
    \end{cases}
    &
\end{align*}

Then, for $i\in\{0,1\}$, $\diamond (yi) = \diamond (y)* i *\neg i$, so, if $F$ is defined by $\diamond{\sf TR}$ from $H$,
\begin{align*}
    F(\diamond (yi),p,x) &= H(\diamond (yi),p,x,F((\diamond y)i,p01,x),F((\diamond y)i,p10,x))&\\
    &= 
    \begin{cases}
    F(\diamond (y)i,p01,x) \wedge F(\diamond (y)i,p10,x) & \text{ if $i = 0$}\\
    F(\diamond (y)i,p01,x) \vee F(\diamond (y)i,p10,x) & \text{ if $i = 1$}
    \end{cases}&\\
    &=
    \begin{cases}
    F(\diamond y,p0101,x) \wedge F(\diamond y,p1010,x) & \text{ if $i = 0$}\\
    F(\diamond y,p0101,x) \vee F(\diamond y,p1010,x) & \text{ if $i = 1$}
    \end{cases}
    &
\end{align*}

Given $\diamond \alpha(x)$ as the first input position, the function $F$ will simulate the alternation mechanism of $M'$, except that instead of ``guessing'' $\diamond j$, it ``guesses'' $(\diamond j)*(\diamond j)$.
Thus, we only have to define a base function $G''(p,x)$ which:
\begin{enumerate}
\itemsep0em 
    \item reads its first input $p$ as a sequence of blocks of length $4$, keeping the first two bits of each block (which can be done in $m\cal{C}$, by recursion on size only), obtaining a word $\diamond u\diamond\!v$ with $u\in\{0,1\}^{|x|}$ and $v\in\{0,1\}^{q(|x|)^2}$
    \item computes $\chi_\preceq(\diamond u,x)\wedge G'(\diamond u,\diamond v)$
\end{enumerate}
Defining $F = \diamond{\sf TR}[G'',H,1]$ (the size of $F$ is always bounded by $1$), we have that $1_A(x) = F(\diamond \alpha(x),\eps,x)$, so $\bff{mPSPACE} \subseteq m\cal{PS}$.
\end{proof}

Note that the step function in $\diamond{\sf TR}$ uses the $\diamond$ structure of the recursion variable $y$, which can be created \textit{and} the $\diamond$ of the path variable, when choosing which path to return.
Due to Theorem \ref{thm:tree_recursion_easy}, it seems unlikely that this latter usage can be simulated with ordinary tree recursion.

The advantage of the above characterization is that no \textit{negative operations} are required explicitly, so, instead of having to allow negative operations and controlling their use, we can simply construct an induction axiom that will represent the form of recursion above.
\subsection{A precise characterization as classes of functions}\label{sec:predicates_not}
Oitavem \cite{oitavem:08} used tree recursion to characterize \bff{FPSPACE}, the set of \textit{functions} computable in polynomial space (with a space bound in the output tape as well), not just its $0-1$ valued functions.
Actually, \cite{oitavem:08} characterizes $\bff{FP}^{\bff{PSPACE}}$, which in turn equals $\bff{FPSPACE}$: since all $\bff{FPSPACE}$ functions are polynomially bounded and the problem of obtaining the $n$th bit of $F(x)$ reduces to computing the two $\bff{PSPACE}$ problems $B_i := \{(x,n)\,:\,F(x)(n) = i\}$, for $i\in\{0,1\}$, a $\bff{FP}^{\bff{PSPACE}}$ function can reconstruct $F$ by successively concatenating the result of querying $B_0$ and $B_1$.
For example, if $|F(x)| = 2$, then
\begin{align*}
    &F(x) = \underbrace{B_1(x,1)}_{1\leftrightarrow F(x)(1)=1} * \underbrace{B_1(x,0)}_{1 \leftrightarrow F(x)(0)=1}&
\end{align*}
If it happens that $|F(x)|=1$, then $F(x)(1)=\eps$ so both $B_1(x,1)=0$ and $B_0(x,1)=0$.
Thus a $\bff{FP}^{\bff{PSPACE}}$ querying the $\bff{PSPACE}$ problems $B_i$ can also return the correct length of $F(x)$ by concatenating the word constructed so far with $\eps$, whenever both sets return ``no''.

This last point is precisely what cannot be done by positive machines.
Since a $m\cal{C}$ function must be size invariant, it cannot internalize a condition where it outputs $0$, $1$, or $\eps$, depending on the answers of the $B_i$s.

In this section we show that this cannot be avoided.\footnote{The proof was given by Claude (Anthropic) and the details filled in by the author.} This will require a slight detour, but the idea is the following: the size of any function in $m\cal{PS}$ can be calculated in linear space, which is not the case for all \bff{mFPSPACE} functions.

In this section we will refer to functions over the set of natural numbers $\bb{N}$, written in binary notation, and over $0-1$ words from the word algebra $\bb{W}$. To recall, these are in correspondence as follows:
\vspace{-0.2cm}
\begin{figure}[H]
\begin{center}
\begin{tikzpicture}[node distance=0.5cm]
    \node (epsilon) {$\epsilon$};
    \node[right=of epsilon] (0) {$0$};
    \node[right=of 0] (1) {$1$};
    \node[right=of 1] (00) {$00$};
    \node[right=of 00] (01) {$01$};
    \node[right=of 01] (10) {$10$};
    \node[right=of 10] (dots) {$\,\ldots$};

    \node[below=of epsilon] (0n) {$0$};
    \node[below=of 0] (1n) {$1$};
    \node[below=of 1] (2n) {$10$};
    \node[below=of 00] (3n) {$11$};
    \node[below=of 01] (4n) {$100$};
    \node[below=of 10] (5n) {$101$};
    \node[right=of 5n] (dotsn) {$\ldots$};

    \draw[<->] (epsilon) -- (0n);
    \draw[<->] (0) -- (1n);
    \draw[<->] (1) -- (2n);
    \draw[<->] (00) -- (3n);
    \draw[<->] (01) -- (4n);
    \draw[<->] (10) -- (5n);

    \node[right=of dots] {(0-1 words in $\bb{W}$)};
    \node[right=of dotsn] {(binary numbers in $\bb{N}$)};
\end{tikzpicture}
\end{center}
\end{figure}
\vspace{-0.6cm}
Clearly, in linear space one can move from one representation to the other.
To distinguish them we will use variables as $n$ and $m$ for binary number in $\bb{N}$ and $x,y,p$ for words in $\bb{W}$. Additionally, we will often specify the domain and codomain of the functions.

We start with a few auxiliary lemmas and definitions.

\begin{defn}
Let $0$, $1$, $+$, $\times$, $\min$, $\max$ have their usual interpretations over $\bb{N}$.
$F:\bb{N}^{k+1}\to\bb{N}$ is defined by bounded recursion from $G,H,K$, written $F = {\sf BR}[G,H,K]$, if $F (n, \vec{n}) \leq K(n, \vec{n})$ for all $n$, $\vec{n}$ and:
\begin{align*}
    &F (0, \vec{n}) = G(\vec{n})&\\
    &F (n + 1, \vec{n}) = H(n, \vec{n}, F (n, \vec{n}))&
\end{align*}
\end{defn}

The function algebra $[0, 1, +, \times, \min, \max, \pi ; {\sf COMP}, {\sf BR}]$ over $\bb{N}$ is the second level $\cal{E}^2$ of Grzegorczyk's hierarchy \cite{grzegorczyk:53} and is actually equivalent to a familiar class of functions:\footnote{See also Clote \cite[Theorem 3.36]{clote:99}.}

\begin{thm}[\cite{ritchie:63}]
$\cal{E}^2 = \bff{FLINSPACE}$.
\end{thm}

As it turns out, the size of any $m\cal{C}$ function can be calculated in linear space from the size of its inputs \cite[Lemma 20]{das:18}.
The proof idea is simple: one shows that, to all initial functions of $m\cal{C}$ corresponds a ``size function'' in $\cal{E}^2$ (for example, to the smash $\#$ in $\bb{W}$ corresponds multiplication $\times$ in $\bb{N}$), and uses composition and {\sf BR} in $\cal{E}^2$ to obtain size functions in $\cal{E}^2$ for functions defined in $m\cal{C}$ by composition and {\sf BRN}.

This is also true for $m\cal{PS}$.

\begin{defn}\label{def:predicatbe}
Call a function $F:\bb{W}^k\to\bb{W}$ \bff{LINSPACE}-predictable if there is a function $l_F:\bb{N}^k\to\bb{N}$ in $\cal{E}^2$ such that, for all $\vec{x}$, $|F(\vec{x})| = l_F(|\vec{x}|)$.
\end{defn}

\begin{lemm}\label{lemm:predictable}
The functions in the algebra $m\cal{PS}$ are \bff{LINSPACE}-predictable.
\end{lemm}
\begin{proof}
The proof is made by induction on the structure of $m\cal{PS}$.
For example, to the smash function $\#$ corresponds multiplication over $\bb{N}$ ($|x\# y| = |1^{|x|\cdot |y|}| = |x|\times |y|$) and to the join function $\vee$ corresponds $\max$ ($|x\vee y| = \max(|x|,|y|)$).
All initial functions and composition are covered in \cite[Lemma 20]{das:18}, so we only have to prove that, if the size of $G,H,K$ can be calculated in $\cal{E}^2$, then so can the size of $F = \diamond{\sf TR}[G,H,K]$.

Take $G,H,K\in m\cal{PS}$ and, by induction, take their size functions in $\cal{E}^2$, $l_G$, $l_H$ and $l_K$.
Since $F$ is size invariant (as both $H$ and $G$ are), $|F(y,p01,x)| = |F(y,p10,x)|$, so we only have to worry about (the size of) one of the branches.
Let
\begin{align*}
    &l_H'(n_1,n_2,n_3,n_4) := l_H(n_1+1,n_2,n_3,n_4,n_4)&
\end{align*}
which is in $\cal{E}^2$ as well.
Define 
\begin{align*}
    &l_F(0,n_2,n_3) = l_G(n_2,n_3)&
    &l_F(n_1+1, n_2,n_3) = l_H'(n_1, n_2 , n_3, l_F(n_1, n_2+2,n_3))&
\end{align*}
Since $F = \diamond{\sf TR}[G,H,K]$, we have that
\begin{align*}
    |F(\eps,p,x)| &= |G(p,x)| = l_G(|p|,|x|) = l_F(|\eps|,|p|,|x|) &\\
    |F(yi,p,x)| &= |H(yi,p,x,F(y,p01,x),F(y,p10,x))|&\\
    &= l_H(|yi|,|p|,|x|,|F(y,p01,x)|,|F(y,p10,x)|)&\\
    &= l_H'(|y|,|p|,|x|,|F(y,p01,x)|)&\\
    &= l_H'(|y|,|p|,|x|,l_F(|y|,|p|+2,|x|))&\\
    &=l_F(|yi|,|p|,|x|)&
\end{align*}
so we just have to show that $l_F\in\cal{E}^2$.
This can be done by reducing the above recursion to a standard definition by {\sf BR}, but it is easier to just construct a \bff{FLINSPACE} algorithm for it.
This will work by remarking that, on input $n_1,n_2$ (the size of $yi$ and $p$) the size $m$ of the path variable arriving at the base function $G$ is $m = n_2 + 2n_1$. This can be easily shown by induction, as in each recursion step the size of the path variable is increased by $2$. 

\begin{algorithm}[H]
\caption{Computing the size of $F$ in linear space}
\textbf{Input:} $n_1,n_2,n_3$\;
\If{$n_1 = 0$}{
    \Return $l_G(n_2,n_3)$\;
}
$u := n_2+2n_1$\;
$v:=l_G(u,n_3)$\;
\For{$j=0,\dots,n_1-1$}{
    $u := u-2$\;
    $v:=l_H'(j,\,u,\,n_3,\,v)$\;
}
\Return $v$
\end{algorithm}

Only the counter $j$, the current value of $v$ and $u$, and the space to compute $l_H'$ are stored at each step in the loop, all of which have linear length in the size of the input and bounded by the linear sized bounding function $l_K$.
Thus, the whole computation runs in linear space and $l_F\in\cal{E}^2$.
\end{proof}

To clarify, suppose that $F\in m\cal{PS}$ and take $l_F$ given by the results above.
Then, if $F(100) = 101010$, $l_F(11) = 110$ (in decimal notation: $l_F(3) = 6$).
That is, $l_F$ takes as input a natural number $n=|x|$ written in binary, and outputs another one $m = |F(x)|$ written in binary as well.

This actually allows one to obtain the following separation:

\begin{thm}\label{thm:not_mFPSPACE}
$m\cal{PS}\subsetneq \bff{mFPSPACE}$.
\end{thm}
\begin{proof}
From the space hierarchy theorem \cite{stearns:65}, take $L\subseteq\bb{W}$ such that $L\in\bff{PSPACE}\setminus \bff{LINSPACE}$.
Define 
\begin{align*}
    &F(x) = 
    \begin{cases}
        1   &   \text{ if } |x|\in L\\
        11  &   \text{otherwise}
    \end{cases}&
\end{align*}
To compute $F$ it suffices to compute $L$, so $F\in\bff{FPSPACE}$.
Additionally, if $x\preceq y$, $|x|=|y|$, so $F(x)=F(y)$.
Thus, $F$ is monotone, whence $F\in\bff{mFPSPACE}$.

Now, suppose that $F\in m\cal{PS}$. 
From Lemma \ref{lemm:predictable}, and since we can convert binary (over $\bb{N}$) to $0-1$ (over $\bb{W}$) notation in linear space, let $l_F:\bb{W}\to\bb{W}$ be the $\bff{FLINSPACE}$ function such that, for all $x$, $|F(x)| = l_F(|x|)$ (with $|F(x)|$ and $|x|$ given in $\bb{W}$ notation).
Then, $l_F(|x|) = 0$ if $F(x)=1$, and $l_F(|x|) = 1$ if $F(x)=11$ (recall that, in $\bb{W}$ notation, $0$ is ``one'' and $1$ is ``two'').

More importantly, $x\in L$ iff, for $y$ of size $x$ (a word of size exponential in $|x|$) $F(y) = 1$, iff $l_F(|y|) = 0$, iff $l_F(x) = 0$. 
We have thus arrived at the following $\bff{LINSPACE}$ algorithm to compute $L$, a contradiction.

\begin{algorithm}[H]
\caption{Computing $L$ in linear space}
\textbf{Input}: $x$\;
$z := l_F(x)$\;
\textbf{Accept} iff $z=0$
\end{algorithm}

Since $L\notin \bff{LINSPACE}$, the size of $F$ cannot be calculated in linear space, whence $F$ is not in $m\cal{PS}$.
\end{proof}

This means that $m\cal{PS}$ captures only a proper subset of \bff{mFPSPACE}. A similar remark can be made about $m\cal{C}$, although there the class constructed is meant to capture \bff{posFP}, not \bff{mFP}.

As classes of functions, $m\cal{C}$ and $m\cal{PS}$ characterize:

\begin{thm}\label{thm:precise_characterization}
The following hold:
\begin{enumerate}
\itemsep0em
    \item $m\cal{C}$ characterizes the \bff{LINSPACE}-predictable functions computable by \bff{P}-uniform monotone circuit families \cite{das:18}
    \item $m\cal{PS}$ characterizes the \bff{LINSPACE}-predictable functions in \bff{mFPSPACE}
\end{enumerate}
\end{thm}
\begin{proof}
The first statement is proven in \cite[Theorem $21$]{das:18}.
Regarding the second, the fact that all $m\cal{PS}$ functions are \bff{LINSPACE}-predictable and in \bff{mFPSPACE} follows from the proof of Theorem \ref{thm:mpspace_characterization} and Lemma \ref{lemm:predictable}.
For the converse inclusion, suppose that $F\in\bff{mFPSPACE}$ is \bff{LINSPACE}-predictable. Then, from \cite[Theorem $21$]{das:18}, there is a $m\cal{PS}$ (actually a $m\cal{C}$) functions $T$ such that, for all $\vec{x}\in\bb{W}$, $|F(\vec{x})| = |T(\vec{x})|$.\footnote{One simply simulates $\cal{E}^2$ definitions with unary encodings in $m\cal{C}$ or $m\cal{PS}$.}

As discussed at the start of this section, the set $B_1 = \{(\vec{x},y)\,;\,F(\vec{x})(|y|)=1\}$, containing the tuples $(\vec{x},y)$ for which the $|y|$th bit of $F(\vec{x})=1$ is in \bff{mPSPACE}, whence it can be computed by some function $G\in m\cal{PS}$.
Thus, 
\begin{align*}
    &F(\vec{x}) = G(\vec{x},1^{|T(\vec{x})|-1})*G(\vec{x},1^{|T(\vec{x})|-2}) * \cdots * G(\vec{x},\eps)&
\end{align*}
which, since iterated concatenation can be done in $m\cal{PS}$, shows that $F\in m\cal{PS}$ as well.
\end{proof}

\section{The theory \texorpdfstring{$\ms{\sf BASIC}^+$}{BASIC+}}\label{sec:basic_theory}
We now introduce the basic theory on which the applicative-theoretic characterizations of \bff{posP} and \bff{mPSPACE} will be based on.

It is based on the language $\cal{L}$ below, which is similar to the theory {\sf PTO} from Strahm's PhD thesis \cite[Section $3.1$]{strahm:96}. The main difference is that we have a specific predicate that distinguishes words from bits, which we use to make a ``uniform'' induction axiom.

\begin{defn}\label{def:L}
The language $\cal{L}$ is defined as follows:
\begin{align*}
    &(\text{terms})\,\,t:=\cal{X}\,|\,\ms{k}\,|\, \ms{s}\,|\, \eps\,|\, \ms{0}\,|\, \ms{1}\,|\, \ms{p_W}\,|\, \ms{*}\,|\, \ms{\times}\,|\, \ms{\dot{\wedge}}\,|\, \ms{\dot{\vee}}\,|\, \ms{c}_{\ms{\eps}}\,|\, \ms{c}_{\ms{\leq}}\,|\,(t\cdot t)&\\
    &(\text{formulas})\,\,A:=\ms{B}(t)\,|\,\ms{W}(t)\,|\,t=t\,|\,\neg A\,|\,A\wedge A\,|\,A\vee A\,|\,A \to A\,|\,(\exists x)A\,|\,(\forall x)A&
\end{align*}
where $\cal{X} = \{x,y,z,f,g,h,\dots\}$ is a set of variables and the universe of the quantifiers is the set of all terms.
\end{defn}

The binary function symbol $\cdot$ represents application of terms -- the ability to freely apply terms to each other gives \textit{applicative theories} their name.
We represent term application $(t\cdot s)$ simply with juxtaposition of terms $ts$, adopting the convention of association to the left, for $n\geq 2$ terms. We adopt the same convention of association for iterations of $\wedge$ and $\vee$.

The predicate $\ms{W}$ stands for ``being a binary word'', which is required to distinguish which terms represent elements of $\bb{W}$ and which do not, and $\ms{B}$ for ``being a bit''.
The term $\ms{c_\eps}$ is the \textit{conditional on the empty word}, and the term $\ms{c_\leq}$ the comparison of \textit{size}.

To increase readability, and when no confusion arises, we also adopt the following abbreviations:
\begin{itemize}
\itemsep0em
    \item for $i\in\ms{B}$, $si:=s\ms{*}i$ (in case $s=\eps$, we simply write $i$)
    \item $s\leq t:=\ms{c}_{\leq}st = \ms{1}$ (comparison of size) and $s\,\ms{|}\,t:=\ms{c}_{\ms{\eps}}(\ms{c}_{\leq}st)ts$, which is $s$ if $\ms{c}_{\leq}st=\ms{1}$ (so $s\leq t$), and $t$ if $\ms{c}_{\leq}st=\ms{\eps}$ (so $t<s$)
    \item $s_1,\dots,s_n\in \ms{W}:=\ms{W}(s_1)\wedge\dots\wedge\ms{W}(s_n)$
    \item $(\forall x_1,\dots,x_n\in\ms{W})A:=(\forall x_1)\dots(\forall x_n)(x_1,\dots,x_n\in\ms{W}\to A)$
    \item $t:\ms{W}^n\to\ms{W}:=(\forall x_1,\dots,x_n\in\ms{W})\ms{W}(tx_1\dots x_n)$
    \item $(\exists x\leq y)\,A:=(\exists x)(\ms{W}(x)\wedge x\leq y\wedge A)$
\end{itemize}

Note that the language $\cal{L}$ is a minimal language, containing only the terms that are required to reason about the function algebras defined above: 
the basic functions of $m\cal{I}$ get corresponding terms in $\cal{L}$;\footnote{We use $\ms{\times}$ rather than $\ms{\#}$ as this is also the term used in \cite{strahm:03}. This is not a problem since $\ms{\times}\in m\cal{C}$ (so the upper bound is not affected) and $x\ms{\#} y = 1\ms{\times}(x\times y)$ (so the lower bound is not affected).}
the constants $\ms{k}$ and $\ms{s}$ mimic the combinators, allowing terms defined by recursion;
the terms $\ms{c_\eps}$, $\ms{p_W}$ and $\ms{c_\leq}$ allows us to simulate \textit{bounded} recursion scheme.

We will usually use lower case letters to denote $\cal{L}$ terms, upper case letters to denote $\cal{L}$ formulas or functions over (cartesian products of) $\bb{W}$, and Greek letters to denote elements of $\bb{W}$.
To each word $\sigma \in \bb{W}$, we associate a canonical term $\ov{\sigma}\in\cal{L}$, which is constructed by application of $\ms{0}$ and $\ms{1}$ to $\ms{\eps}$ through $\ms{*}$.
This difference to usual constructions using successors allows a \textit{uniform} treatment of the input.

\begin{defn}\label{def:posB}
$\ms{BASIC^+}$ is the theory defined over $\cal{L}$, based on classical logic with equality and extensionality, containing further the (universal closure of the) following non-logical axioms:

\,

\noindent I. Combinatory algebra:\\
$\ms{k} x y = x$,\\
$\ms{s} xyz = x z (y z)$

\,

\noindent II. Bits and words:\\
$\ms{B}(\ms{0})\wedge \ms{B}(\ms{1})$,\\
$\ms{B}(i) \to \eps\ms{*}i =i\wedge i\ms{*}\eps = i$,\\
$\ms{W}(\eps)\,\,\wedge\,\,(\ms{W}(x)\wedge\ms{B}(i) \to \ms{W}(x\ms{*}i))$,\\
$x\ms{*}\ms{0}\neq x\ms{*}1\,\,\wedge\,\,x\ms{*}\ms{0}\neq \eps\,\,\wedge\,\,x\ms{*}\ms{1}\neq \eps$

\,

\noindent III. Predecessor:\\
$\ms{p_W} : \ms{W}\to \ms{W}$,\\
$\ms{p_W}\eps = \eps$,\\
$\ms{W}(x)\wedge\ms{B}(i)\to \ms{p_W}(x\ms{*}i)= x$

\,

\noindent IV. Conditional on length:\\
$\ms{c_\ms{\eps}} \eps y z = y$,\\
$\ms{W}(x)\wedge\ms{B}(i) \to \ms{c_\ms{\eps}} (x\ms{*} i) y z = z$

\,

\noindent V. Word concatenation and multiplication:\\
$\ms{*}:\ms{W}^2\to \ms{W}$,\\
$\ms{W}(x) \to x \ms{*} \eps = x\,\,\wedge\,\,\eps \ms{*} x = x$,\\ 
$\ms{W}(x)\wedge \ms{W}(y)\wedge \ms{B}(i)\to x \ms{*} (y\ms{*} i) = (x\ms{*}y)\ms{*} i$,\\
$\ms{\times} :\ms{W}^2\to \ms{W}$,\\
$\ms{W}(x) \to x \ms{\times} \eps = \eps\,\,\wedge\,\,\eps \ms{\times} x = \eps$,\\
$\ms{W}(x)\wedge \ms{W}(y)\wedge\ms{B}(i)\to x \ms{\times} (y\ms{*} i) = (x\ms{\times} y)\ms{*} x$

\,

\noindent VI. Size comparison relation\\
$\ms{W}(x)\wedge \ms{W}(y)\to \ms{c_\leq}xy=\eps\vee \ms{c_\leq}xy=1$,\\
$\ms{W}(x)\wedge x\leq \eps \to x=\eps$,\\
$\ms{W}(x)\wedge \ms{W}(y)\wedge x\leq y \to x\leq \ms{p_W}y\vee 1\ms{\times} x=1\ms{\times} y$,\\
$\ms{W}(x)\wedge \ms{W}(y) \wedge (x\leq \ms{p_W}y\vee 1\ms{\times} x=1\ms{\times} y) \to x\leq y$

\,

\noindent VII. Meets and joins:\\
$\ms{\dot{\wedge}}:\ms{W}^2\to\ms{W}$,\\
$\ms{W}(x)\to \eps\ms{\dot{\wedge}} x = \eps \wedge x\ms{\dot{\wedge}}\eps = \eps$,\\
$0\ms{\dot{\wedge}}0 = 0\wedge 1\ms{\dot{\wedge}}0 = 0\wedge 0\ms{\dot{\wedge}}1 = 0 \wedge 1\ms{\dot{\wedge}}1 = 1$,\\
$\ms{W}(x)\wedge\ms{W}(y)\wedge\ms{B}(i)\wedge\ms{B}(j) \to (x\ms{*}i)\ms{\dot{\wedge}} (y\ms{*}j) = (x\dot{\wedge} y) * (i\,\ms{\dot{\wedge}}\, j)$,\\
$\ms{\dot{\vee}}:\ms{W}^2\to\ms{W}$,\\
$\ms{W}(x) \to \eps\ms{\dot{\vee}} x = x\wedge x\dot{\vee}\eps = x$,\\ 
$0\ms{\dot{\vee}}0 = 0\wedge 1\ms{\dot{\vee}}0 = 1\wedge 0\ms{\dot{\vee}}1 = 1 \wedge 1\ms{\dot{\vee}}1 = 1$,\\
$\ms{W}(x)\wedge\ms{W}(y)\wedge\ms{B}(i)\wedge\ms{B}(j) \to (x\ms{*}i)\ms{\dot{\vee}} (y\ms{*}j) = (x\dot{\vee}y)*(i\,\ms{\dot{\vee}} \,j)$
\end{defn}

A (term) model for $\ms{BASIC^+}$ will be given in Section \ref{sec:model_posB}.
First, note that, as a consequence of the combinatorial algebra axioms, we have the ability to represent abstraction and recursion:

\begin{lemm}\label{lemm:fixpoint}\,
\begin{itemize}
\itemsep0em
    \item \textit{Abstraction} \cite[Section $7.1$]{barendregt:84}: For each term $t\in\cal{L}$ and variable $x$, there is an $\cal{L}$ term $(\lam x.t)$, whose free variables are those of $t$, excluding $x$, such that $\ms{BASIC^+}\vdash (\lam x.t) x = t$ 
    \item \textit{Recursion} \cite[Corollary $6.1.3$]{barendregt:84}: Let $\tt{rec}:= \lam f.(\lam y.f(yy))(\lam y.f(yy))$. Then, for any $\cal{L}$ term $t$, $\ms{BASIC^+}\vdash \tt{rec}\, t = t\,(\tt{rec}\, t)$
\end{itemize}
\end{lemm}

Note that $(\lam x.t)$ simply denotes a term, it is not actually lambda abstraction. However, the name is suggestive, as it does represent the term which, when applied to $s$, is provably equal to the term $t$ with all occurrences of $x$ replaced with $s$. 
We will often simply say that a term $t$ returns $s$ on input $x$, instead of writing $\ms{BASIC^+}\vdash tx = s$.
We will also write $\lam x_1,\dots,x_n.\,t$ to denote the term $(\lam x_1.\dots(\lam x_n.\,t)\dots)$.
\subsection{A model for \texorpdfstring{$\ms{\sf BASIC}^+$}{BASIC+}}\label{sec:model_posB}
Due to the totality of application, recursion-theoretic models for $\ms{BASIC^+}$ are no longer possible \cite{jager:95}, so the standard models for \textit{total} applicative theories are (open) term models. 
We construct a model below, following a similar exposition as in Cantini \cite{cantini:05} (see also \cite[Section $1.3.2$]{strahm:96}).

The \textit{base} of $\ms{BASIC^+}$ is an the \textit{equational} theory based on combinatory logic with equality and extensionality (see \cite[Chapter $7.1$]{barendregt:84}). Being equivalent to $\lam\eta$ \cite[Theorems $3.3.2$ and $7.3.12$]{barendregt:84} this is a consistent \textit{equational} theory \cite[Corollary $2.1.38$]{barendregt:84} (it does not prove all closed equalities).
Now, denote by $\lam\eta^+$ the extension of $\lam\eta$ with the reduction obtained from the axioms defining the \textit{new} constants of $\cal{L}$ (note that the predicates $\ms{B}$ and $\ms{W}$, in the premises of some equalities, restrict the obtained reductions).
One can verify that the obtained reduction satisfies the Church-Rosser property (whenever $a\to_{\lam\eta^+}^* b$ and $a\to_{\lam\eta^+}^* c$, there is $d$ such that $b\to_{\lam\eta^+}^* d$ and $c\to_{\lam\eta^+}^* d$), whence the consistency of $\lam\eta^+$ follows.

\begin{defn}\label{def:model}
Define the model $M(\lam\eta^+)$, and respective interpretation, as follows:
\begin{itemize}
\itemsep0em
    \item the universe of $M(\lam\eta^+)$ is the set of all $\cal{L}$ terms
    \item the constants and variables of $\cal{L}$ are interpreted as the respective terms, and term application is interpreted as application in $\cal{L}$
    \item equality is interpreted as the congruence relation induced by equational provability in $\lam\eta^+$
    \item $\ms{W}$ is interpreted as the set of all terms $t$, such that, for some $\sigma\in\bb{W}$, $\lam\eta^+\vdash t=\overline{\sigma}$
    \item $\ms{B}$ is interpreted as the set of all terms $t$, such that, for some $\sigma\in\{0,1\}$, $\lam\eta^+\vdash t=\overline{\sigma}$
\end{itemize}
\end{defn}

From the consistency of $\lam\eta^+$, $M(\lam\eta^+)$ is not a trivial model.
As usual, we write $M(\lam\eta^+) \vDash A$ in order to express that the formula $A$ is true in $M(\lam\eta^+)$.
\section{Theories characterizing positive complexity}\label{sec:theories}
So far we have referred to the ability of theories to represent and prove the totality of certain functions. We now make that notion precise.

\begin{defn}\label{def:provably_total}
Let {\sf T} be a theory extending $\ms{BASIC^+}$.
A function $F:\bb{W}^n \to \bb{W}$ is ${\sf T}$-\textit{represented} by a closed term $f\in\cal{L}$ if
\begin{align}
    &\text{For all } w_1,\dots,w_n\in\bb{W}, {\sf T} \vdash f\,\,\ov{w_1}\dots\ov{w_n} = \ov{F(w_1,\dots,w_n)}&\label{eq:condition_1} 
\end{align}
\end{defn}

As the ``for each'' statement in the definition is not quantifying inside the theory, any function in $m\cal{C}$ and $m\cal{PS}$ can indeed be $\lam\eta^+$-represented by some closed $\cal{L}$ term (see Proposition \ref{prop:lower_bound} for an example).
Thus, we may drop the name of the theory in this condition, and simply write that a term represents a function.

\begin{defn}\label{def:comp_pred}
Let {\sf T} be a theory extending $\ms{BASIC^+}$.
Denote by $\comp{T}$ the set of functions $F:\bb{W}^n\to\bb{W}$ for which there is a term $f$, {\sf T}-representing $F$, such that
\begin{align}
    &{\sf T} \vdash f : \ms{W}^n \to \ms{W}&\label{eq:condition_2} 
\end{align}
\end{defn}

Condition \eqref{eq:condition_2} is the interesting one, with regards to characterizing complexity classes, and requires one to strengthen $\ms{BASIC^+}$ with forms of \textit{induction}.
\subsection{The theory {\sf posPT}}
Due to the expressive power of applicative theories, allowing induction on positive formulas yields already theories of considerable strength. 
Intuitively, if $F$ is a primitive recursive function defined as $F(yi,x) = H(yi,x,F(y,x))$, then with $A(y)$ defined as $\ms{W}(fyx)$, for $f$ an $\cal{L}$-term representing $F$, induction on $A$ yields the totality of $f$.
In particular, and even in our case with only monotone functions, exponentially growing functions can be proven to be total.

Thus, to obtain classes of computational complexity, we must restrict the formulas to which induction can be applied to.

\begin{defn}[\cite{strahm:03}]\label{def:pi_and_sigma_formulas}
$\Sigma_\ms{W}^\ms{b}$ denotes the class of formulas of the form $A(y):=(\exists z\leq by)\,B(b,y,z)$ for $B(b,y,z)$ a positive ($\neg$-free and $\to$-free) and $\ms{W}$-free formula.
The term $b$ is called the \textit{bounding term}.
\end{defn}

The notation $A(y)$ simply indicates that the variable $y$ is free in $A$, and we may include other variables. Note that the matrix $B$ of a $\Sigma_\ms{W}^\ms{b}$ formula can have unrestricted existential and universal quantifiers, but these cannot range over $\ms{W}$, as $B$ must be $\ms{W}$-free.
This prevents $B$ from ``hiding totality statements'', with outputs that are not bounded by the bounding term.
The predicate {\sf B} is harmless, as the size of words in {\sf B} is exactly $1$.

A typical $\Sigma_\ms{W}^\ms{b}$ takes the form $(\exists z\leq byx)\,fyx = z$, which states that $fyx=z\in\ms{W}$ (recall the abbreviations given in Section \ref{sec:basic_theory}) and that $z\leq byx$.

\begin{defn}\label{def:induction_on_notation}
Denote by $(\BSI)$ the scheme which includes, for every formula $A\in\Sigma_\ms{W}^\ms{b}$, with bounding term $b$, the following axiom:\footnote{More formally, we require the first totality statement to be of the form $b:\ms{W}^n\to\ms{W}$, if $A$ contains the inequality $\exists z\leq b\vec{x}$, with $n$ variables for $b$. We will always omit the arity in the totality statement for $b$ to simplify the notation.}
\begin{align*}
    &\Big(b:\ms{W}\to\ms{W}\,\,\wedge\,\,A(\eps)\,\,\wedge\,\,\big(\forall y \in\ms{W},i\in\ms{B}\,\,A(y)\to A(yi)\big)\Big)
    \to \forall y \in\ms{W}\,\,A(y)&\tag{$\BSI$}
\end{align*}
\end{defn}

Note that, although similar to Strahm's \cite{strahm:03} induction axiom, there is an important difference: instead of $A(y)\to A(y0)\wedge A(y1)$ the step formula $A(y)\to A(yi)$ treats both cases $i=0$ and $i=1$ \textit{uniformly}.
The effect of this change will be clear when we move to the realizability theorems.

We can now state our first characterization:

\begin{defn}\label{def:posP_theory}
${\sf posPT}:=\ms{BASIC^+}+(\BSI)$.
\end{defn}

\begin{thm}\label{thm:characterization}
$\comp{posPT} = m\cal{C}$.
\end{thm}
\begin{proof}
Consequence of Propositions \ref{prop:lower_bound} and \ref{prop:upper_bound}.
\end{proof}
\subsection{The theory {\sf mPST}}
To obtain \bff{mPSPACE} we introduce a form of tree-induction axiom, similar to \cite{calamai:08,cantini:08} (see the review given in Strahm \cite[Section $7$]{strahm:10}), but which, once again, treats the cases $i=0$ and $i=1$ uniformly.
These schemes are proof-theoretic analogous of the recursion scheme $\diamond{\sf TR}$ introduced above.

\begin{defn}\label{def:tree_induction_on_notation}
Denote by $(\BTI)$ the scheme which includes, for every formula $A\in\Sigma_\ms{W}^\ms{b}$, with bounding term $b$, the following axiom: 
\begin{align*}
    &\Big(b:\ms{W}\to\ms{W}\,\,\wedge\,\,(\forall p\in\ms{W})A(\eps,p)\,\,\wedge\,\,\big(\forall y,p \in\ms{W},i\in\ms{B}\,\,A(y,p01)\wedge A(y,p10)\to A(yi,p)\big)\Big)&\notag\\
    &\qquad\to \forall y,p \in\ms{W}\,\,A(y,p)&\tag{$\BTI$}
\end{align*}
\end{defn}

\begin{defn}\label{def:mPS_theory}
${\sf mPST}:=\ms{BASIC}^++(\BTI)$.
\end{defn}

\begin{thm}\label{thm:characterization_mpspace}
$\comp{mPST} = m\cal{PS}$.
\end{thm}
\begin{proof}
Consequence of Propositions \ref{prop:lower_bound_mpst} and \ref{prop:upper_bound_mpst}.
\end{proof}
\section{Lower bounds}
In both cases below, the lower bound is proven by showing that the applicative theory in question can prove the totality of $\cal{L}$-terms representing the functions in the algebras $m\cal{C}$ and $m\cal{PS}$.
\subsection{Lower bound for {\sf posPT}}
We prove that any $m\cal{C}$ function is provably total in {\sf posPT}.

\begin{prop}\label{prop:lower_bound}
$m\cal{C}\subseteq \comp{posPT}$.
\end{prop}
\begin{proof}
The initial functions of $m\cal{C}$ are either directly represented as constants or easily obtained from them, so we only have to show that $\comp{posPT}$ is closed under composition and bounded recursion on notation.

Composition is trivial, so let $F = {\sf BRN}[G,H,K]$, and, by induction hypothesis, let $g,h,b$ be provably total terms representing the functions $G,H,K$ (in the sense of Definition \ref{def:provably_total}).

Consider the term $r = \tt{rec} t$, where 
\begin{align*}
    &t := \lam fyx.\,\bigg(\ms{c_\eps} y\,(gx)\,\big(hyx(f(\ms{p_W} y)x)\big)\bigg)\,\ms{|}\,(byx)& 
\end{align*}
Then, for $x,y\in\ms{W}$ and $i\in\ms{B}$, the following identities are provable in {\sf posPT}:
\begin{align*}
    &r\eps x = (\tt{rec}t)\eps x = t(\tt{rec}t)\eps x = tr\eps x =  gx\,\ms{|}\,(b\eps x)&\\
    &r(yi)x = tr(yi)x = \big(h(yi)x(ryx)\big)\,\ms{|}\,(b(yi)x)&
\end{align*}
so $r$ represents $F$.

Define the $\Sigma_\ms{W}^\ms{b}$ formula $A(y,x):=(\exists z\leq (byx)) ryx = z$.
Fixing the parameter $x\in\ms{W}$, we use $(\BSI)$ to show that, for every $y\in\ms{W}$, $A(y,x)$ holds.

Since $r\eps x = gx\,\ms{|}\,(b\eps x)$, and $g$ and $b$ are provably total, we conclude $A(\eps,x)$.
Now, assume $A(y,x)$, for $y\in\ms{W}$, and let $i\in\ms{B}$. 
From $A(y,x)$, there is $z\leq (byx)$ (in particular, $z\in\ms{W}$) such that $ryx = z$.
Since $r(yi)x = \big(h(yi)x(ryx)\big)\,\ms{|}\,(b(yi)x)$ and $h$ and $b$ are provably total, we conclude that $\ms{W}(r(yi)x)$.
Moreover, by definition of the cut-off term\footnote{See the abbreviations before Definition \ref{def:posB}.}, $r(yi)x \leq b(yi)x$, so $A(yi,x)$ is proven.

From $(\BSI)$, it follows that $\forall x,y\in\ms{W}A(y,x)$, i.e., 
\begin{align*}
    &(\forall x,y) \big(\ms{W}(x)\wedge\ms{W}(y)\to (\exists z)(\ms{W}(z)\wedge z \leq byx\wedge ryx = z )\big)&    
\end{align*}
In particular, it follows that $r$ is total.
\end{proof}
\subsection{The lower bound for {\sf mPST}}
The lower bound for {\sf mPST} is proven analogously.

\begin{prop}\label{prop:lower_bound_mpst}
$m\cal{PS}\subseteq \comp{mPST}$.
\end{prop}
\begin{proof}
Since composition is trivial, we only have to show that $\comp{mPST}$ is closed under $\diamond{\sf TR}$. 
Let $F = \diamond{\sf TR}[G,H,K]$ (Definition \ref{def:diamon_tree}) and let $g,h,b$ be {\sf mPST}-provably total terms representing the functions $G,H,K$ (Definition \ref{def:provably_total}).

Consider the term $r = \tt{rec} t$, where 
\begin{align*}
    &t := \lam fypx.\,\bigg(\ms{c_\eps} y\,(gpx)\,\big(hypx(f(\ms{p_W} y)(p01)x)(f(\ms{p_W} y)(p10)x)\big)\bigg)\,\ms{|}\,(bypx)&    
\end{align*}
Then, for $x,y\in\ms{W}$ and $i\in\ms{B}$, the following identities are provable in {\sf mPST}:
\begin{align*}
    &r\eps px = (\tt{rec}t)\eps p x = t(\tt{rec}t)\eps p x = tr\eps px =  gpx\,|\,b\eps p x&\\
    &r(yi)px = tr(yi)px = \big(h(yi)px(ry(p01)x)(ry(p10)x)\big)\,\ms{|}\,(b(yi)px)&
\end{align*}
so $r$ represents $F$.

Define the $\Sigma_\ms{W}^\ms{b}$ formula $A(y,p,x):=(\exists z\leq (bypx)) rypx = z$.
Fixing the parameter $x\in\ms{W}$, we use tree induction to show that, for every $y,p\in\ms{W}$, $A(y,p,x)$ holds.

Since $r\eps px = gpx | b\eps px$, and $g$ and $b$ are provably total, we conclude $A(\eps,p,x)$.
Now, assume $A(y,p01,x)$ and $A(y,p10,x)$, for $y,p\in\ms{W}$, and let $i\in\ms{B}$. 
From $A(y,p01,x)$ and $A(y,p10,x)$, there are $z_1\leq (by(p01)x)$ and $z_2\leq (by(p10)x)$ (in particular, $z_1,z_2\in\ms{W}$) such that $ry(p01)x = z_1$ and $ry(p10)x = z_2$.
Since $r(yi)px = \big(h(yi)px(ry(p01)x)(ry(p10)x)\big)\,\ms{|}\,(b(yi)px)$ and $h$ and $b$ are provably total, we conclude that there is $z\leq b(yi)px$ such that $r(yi)px = z$, so $A(yi,p,x)$ follows.

By $(\BTI)$, it follows that $r:\ms{W}^3\to\ms{W}$, which completes the proof.
\end{proof}
\section{The upper bounds}
The upper bounds follow two steps.
First we give a sequent style formulation of {\sf posPT} and {\sf mPST} and prove that their computational power is captured by proofs where only \textit{positive} formulas appear.
Then, we show that, from such proofs, realizing functions in the desired complexity classes can be constructed.
\subsection{Sequent style formulation}\label{sec:sequent_style_formulation}
We give a sequent style formulation of the theories defined, so that non-logical axioms and the main formulas in all non-logical rules are positive.
The idea is to express an implication of the form $A\to B$ as the sequent $A\To B$ and $\neg A$ as the sequent $A\Rightarrow$. 

Our formulation is rather similar to Strahm's \cite{strahm:03}, but we include all details, as we will need to be careful when constructing realizers.
As usual in sequent calculus formulations, we take all substitution instances of an axiom.

\begin{defn}\label{def:sequent_style_formulation}\,

\noindent Combinatory algebra:\\
$\,\,\To\,\,\ms{k} a b = a$,\\
$\,\,\To\,\,\ms{s} abc = a c (b c)$

\,

\noindent Bits and Words:\\
$\To \ms{B}(\ms{0}) \wedge \ms{B}(\ms{1})$,\\
$\To \ms{W}(\eps)$,\\
$\ms{B}(a) \To \eps\ms{*}a =a\wedge a\ms{*}\eps = a$,\\
$\ms{W}(s), \ms{B}(a) \To \ms{W}(s \ms{*} a)$,\\
$x\ms{*}\ms{0} = x\ms{*}1 \To$,\\
$x\ms{*}\ms{0} = \eps \To$,\\
$x\ms{*}\ms{1} = \eps \To$

\,

\noindent Predecessor:\\
$\ms{W}(s) \To \ms{W}(\ms{p_W} s)$,\\
$\To \ms{p_W} \eps = \eps$,\\
$\ms{W}(s),\ms{B}(a) \To \ms{p_W}(s \ms{*} a) = s$

\,

\noindent Conditional on Length:\\
$\To \ms{c_\ms{\eps}} \eps s t = s$,\\
$\ms{W}(r),\ms{B}(a) \To \ms{c_\ms{\eps}} (r \ms{*} a) s t = t$

\,

\noindent Word Concatenation and Multiplication:\\
$\ms{W}(r),\ms{W}(s) \To \ms{W}(r\ms{*} s)$,\\
$\ms{W}(r)\To r \ms{*} \eps = r\wedge \eps  \ms{*} r= r$,\\
$\ms{W}(r),\ms{W}(s),\ms{B}(a)\To r \ms{*} (s \ms{*} a) = (r \ms{*} s) \ms{*} a$,\\
$\ms{W}(r),\ms{W}(s) \To \ms{W}(r\ms{\times} s)$,\\
$\ms{W}(r)\To r \ms{\times} \eps = \eps\wedge \eps\ms{\times} r = \eps$,\\
$\ms{W}(r),\ms{W}(s),\ms{B}(a) \To r \ms{\times} (s \ms{*} a) = (r \ms{\times} s) \ms{*} r$

\,

\noindent Size Comparison Relation:\\
$\ms{W}(r), \ms{W}(s) \To \ms{c}_{\leq}rs = \eps, \ms{c}_{\leq}rs = 1$,\\
$\ms{W}(r),r\leq \eps \To r = \eps$,\\
$\ms{W}(r), \ms{W}(s), r \leq s \To r\leq \ms{p_W}s, 1\ms{\times} r = 1 \ms{\times} s$,\\
$\ms{W}(r),\ms{W}(s),r\leq \ms{p_W}s\vee 1\ms{\times} r = 1 \ms{\times} s\To r\leq s$

\,

\noindent Meets and joins:\\
$\ms{W}(r),\ms{W}(s) \To \ms{W}(r\ms{\dot{\wedge}} s)$,\\
$ \ms{W}(r) \To \eps \ms{\dot{\wedge}} r = \eps \wedge r \ms{\dot{\wedge}} \eps = \eps$,\\
$\To 0 \ms{\dot{\wedge}} 0 = 0 \wedge 1 \ms{\dot{\wedge}} 0 = 0 \wedge 0 \ms{\dot{\wedge}} 1 = 0 \wedge 1 \ms{\dot{\wedge}} 1 = 1$,\\
$\ms{W}(r),\ms{W}(s),\ms{B}(a), \ms{B}(b) \To (r \ms{*} a) \ms{\dot{\wedge}} (s\ms{*}b) = (r\dot{\wedge }s)*(a \ms{\dot{\wedge}} b)$,\\
$\ms{W}(r),\ms{W}(s) \To \ms{W}(r\ms{\dot{\vee}} s)$,\\
$\ms{W}(r)\To \eps \ms{\dot{\vee}} r = r \wedge r \ms{\dot{\vee}} \eps = r$,\\
$\To 0 \ms{\dot{\vee}} 0 = 0 \wedge 1 \ms{\dot{\vee}} 0 = 1 \wedge 0 \ms{\dot{\vee}} 1 = 1 \wedge 1 \ms{\dot{\vee}} 1 = 1$,\\
$\ms{W}(r),\ms{W}(s),\ms{B}(a), \ms{B}(b) \To (r \ms{*} a) \ms{\dot{\vee}} (s \ms{*} b) = (r\dot{\vee} s)\ms{*}(a \ms{\dot{\vee}} b)$

\,

\noindent Extensionality:\\
$(\forall x)(rx = sx)\,\,\To\,\, r = s$ \qquad (for $x$ not a free variable in $s$ or $r$)

\,

\noindent Equality axioms:\\
$\,\,\To\,\,t = t$,\\
$s = t\,\,\To\,\,t = s$,\\
$s = t, t = r\,\,\To\,\,s = r$,\\
$s_1 = t_1 , s_2 = t_2\,\,\To\,\,s_1s_2 = t_1 t_2$,\\
$s = t, \ms{W}(s)\,\,\To\,\,\ms{W}(t)$,\\
$s = t, \ms{B}(s)\,\,\To\,\,\ms{B}(t)$.
\end{defn}

It should be clear that the above is an adequate formulation of $\ms{BASIC}^+$ in a sequent calculus, and that all non-logical axioms have only positive sequents.

Now, all that remains is a sequent style formulation of the two induction axioms $(\BSI)$ and $(\BTI)$.

\begin{defn}\label{def:sequent_style_sigma_induction}
For $A$ a $\Sigma_\ms{W}^\ms{b}$ formula with bounding term $b$, the axiom $(\BSI)$ is expressed by the following sequents:
\begin{prooftree}
    \AxiomC{\stackanchor{$\Gamma,\ms{W}(x)\,\,\To\,\,\ms{W}(bx),\Delta$}{\stackanchor{$\Gamma\,\, \To \,\,\,\,A(\eps),\Delta$}{$\Gamma,\ms{W}(y),\ms{B}(i),A(y) \,\,\To\,\, A(yi),\Delta$}}}
    \UnaryInfC{$\Gamma,\ms{W}(t)\,\, \To\,\,A(t),\Delta$}
\end{prooftree}
Here, $i$, $x$ and $y$ denote fresh variables, not occurring in $\Gamma$ nor $\Delta$.
\end{defn}

\begin{defn}\label{def:sequent_style_tree_induction}
For $A$ a $\Sigma_\ms{W}^\ms{b}$ formula with bounding term $b$, the axiom $(\BTI)$ is expressed by the following sequents: 
\begin{prooftree}
    \AxiomC{\stackanchor{$\Gamma,\ms{W}(u),\ms{W}(v)\,\,\To\,\,\ms{W}(buv),\Delta$}{\stackanchor{$\Gamma,\ms{W}(p)\,\, \To \,\,\,\,A(\eps,p),\Delta$}{$\Gamma,\ms{W}(y),\ms{W}(p),\ms{B}(i),A(y,p01),A(y,p10) \,\,\To\,\, A(yi,p),\Delta$}}}
    \UnaryInfC{$\Gamma,\ms{W}(s),\ms{W}(t)\,\, \To\,\,A(s,t),\Delta$}
\end{prooftree}  
Here, $i$, $u$, $v$, $y$ and $p$ denote fresh variables, not occurring in $\Gamma$ nor $\Delta$.
\end{defn}

Thus, since all non-logical axioms can be formulated using positive formulas only, we obtain a similar result to Strahm \cite{strahm:03} (see also \cite{strahm:10,eberhard:15}):

\begin{prop}\label{prop:positive_posPT}
If ${\sf posPT}\vdash\Gamma\To\Delta$, for $\Gamma$ and $\Delta$ containing only positive formulas, there is a {\sf posPT} derivation of $\Gamma\To\Delta$ where only positive formulas appear.
\end{prop}

\begin{prop}\label{prop:positive_mPST}
If ${\sf mPST}\vdash\Gamma\To\Delta$, for $\Gamma$ and $\Delta$ containing only positive formulas, there is a {\sf mPST} derivation of $\Gamma\To\Delta$ where only positive formulas appear.
\end{prop}

In both cases, the result is proven by following the standard cut elimination procedure for {\sf LK}, reducing the logical complexity of the cut formula until it is positive.
Note that, since induction axioms must be formulated with a positive main formula, we know that the cut elimination procedure will not have to be carried out for a formula obtained by induction.

Since the totality statement of a function is of the form $\ms{W}(x)\To\ms{W}(fx)$, we thus have:

\begin{rmrk}
Proofs containing only positive formulas already capture the computational power of {\sf posPT} and {\sf mPST}.
\end{rmrk}
\subsection{Realizability}\label{sec:realizability}
A \textit{realizer} $\rho\in\bb{W}$ for a positive formula $A$ will be a word that stores: 
(i) the values inside the predicates $\ms{W}$ and $\ms{B}$;
(ii) the logical structure of $A$.
This will allow us to extract computational content from a proof.
The notion of realizability is based on the model $M(\lam\eta^+)$ introduced in Section \ref{sec:model_posB}.

\begin{defn}[\cite{strahm:03}]\label{def:realizability}\,
Realizability for positive formulas is inductively defined as follows:
\begin{itemize}
    \item $\rho \rhdd \ms{W}(t)$ if $M(\lam\eta^+) \vDash t = \ov{\rho}$ 
    \item $\rho \rhdd \ms{B}(t)$ if $\rho\in\{0,1\}$ and $M(\lam\eta^+) \vDash t = \ov{\rho}$ 
    \item $\rho \rhdd (t_1 = t_2)$ if $\rho = \eps$ and $M(\lam\eta^+) \vDash t_1 = t_2$
    \item $\rho \rhdd (\varphi\wedge\psi)$ if $\rho = \pair{\rho_0,\rho_1}$ and $\rho_0 \rhdd \varphi$ and $\rho_1 \rhdd \psi$
    \item $\rho \rhdd (\varphi\vee\psi)$ if $\rho = \pair{1,\rho'}$ and $\rho' \rhdd \varphi$, or $\rho = \pair{11,\rho'}$ and $\rho' \rhdd \psi$
    \item $\rho \rhdd (\forall x)A(x)$ if $\rho \rhdd A(u)$ for a fresh variable $u$
    \item $\rho \rhdd (\exists x)A(x)$ if $\rho \rhdd A(t)$ for some term $t$
\end{itemize}
\end{defn}

In a sequent $\Gamma\To\Delta$, with $\Delta = \{B_1,\dots,B_n\}$, a realizer for $\Delta$ is a pairing of a pointer $i\in\{1,11,\dots,1^n\}$ and a word realizing the respective $B_{|i|}$.
Thus, the above notion is extended to \textit{realizing functions} as follows. 

\begin{defn}\label{def:realizing_function}
Let $\Gamma = \{A_1,\dots,A_n\}$ and $\Delta$ be sets of positive formulas, whose free variables are in the list $\vec{u}$. 
The sequent $\Gamma\To\Delta$ is \textit{realized} by a function $F$ if, for all terms $\vec{s}$ and all $\rho_1,\dots,\rho_n \in\bb{W}$: 
\begin{quote}
Whenever $\rho_i \rhdd A_i[\vec{s}\,]$, for every $i \leq n$, it holds that $F(\rho_1,\dots,\rho_n) \rhdd \Delta[\vec{s}\,]$   
\end{quote}
The function $F$ is called the \textit{realizing function} of $\Gamma\To\Delta$. 
\end{defn}

This is essentially the common notion of realizability (see e.g. \cite[Chapter VII]{beeson:85}), with the difference that the pointer in the realizer for a disjunction is written in unary.
This allows a $m\cal{C}$ function to do a case distinction on the \textit{size} of the pointer, rather than having to do it on its \textit{value}.

\begin{rmrk}\label{rmrk:why_realizability_is_upper_bound}
Suppose that $f$ is a term representing $F:\bb{W}\to\bb{W}$ and that the sequent $\ms{W}(x)\To\ms{W}(f x)$ is realized by $G:\bb{W}\to\bb{W}$.
Then, for any $\rho\in\bb{W}$, $\rho\rhdd\ms{W}(\overline{\rho})$, whence $G(\rho)=\pair{1,\rho'}$ and $\rho'\rhdd\ms{W}(f\,\overline{\rho})$. 
As $f$ represents $F$, it follows that, for every $\rho\in\bb{W}$, $(G(\rho))_1=F(\rho)$.    
\end{rmrk}

Thus, to prove upper bounds on the computational power of {\sf posPT} and {\sf mPST}, we only need to construct realizing functions in the desired classes.
\subsection{Realizing functions for the axioms}

We start with a discussion of the axioms of the theories.

\begin{prop}\label{prop:basic_realizers}
The non-logical axioms of $\ms{BASIC^+}$ can be realized by $m\cal{C}$ functions.
\end{prop}
\begin{proof}
The sequents whose right hand side is only an equality are realized by the function which constantly returns $\pair{1,\eps}$. If the right hand side is a conjunction of equalities, the realizer is not $\pair{1,\eps}$, but rather $\pair{1,\rho_\eps}$, where $\rho_\eps$ is a suitable pairing of $\eps$ with itself as to respect the structure of the conjunction. For example, the function $\sigma\mapsto\pair{1,\pair{\eps,\eps}}$ realizes the sequent $\ms{W}(s)\To s\ms{*}\eps = s\wedge \eps\ms{*}s = s$.
The sequents representing function terms are also realized analogously, with their value as an additional parameter. For example, the function $\sigma,\tau\mapsto \pair{1,\sigma\ms{\dot{\wedge}}\tau}$ realizes the sequent $\ms{W}(r),\ms{W}(s)\To \ms{W}(r\dot{\wedge}s)$.
Thus, we only have to take care of the sequents where a disjunction on the right-hand side appears.

\bff{Case 1}: $\ms{W}(s),\ms{W}(t)\Rightarrow\ms{c}_{\leq}st=\eps,\ms{c}_{\leq}st=1$ (recall that $\ms{c}_{\leq}st=1$ means that $s\leq t$, with respect to the size comparison).
Let $P(\tau,\sigma)$ denote the iterated predecessor, which removes $|\tau|$ bits from $\sigma$ (e.g. $P(1,101) = 10$ and $P(11,1)=\eps$).
Define $F(\sigma,\tau) = \ms{c_\eps}(P(\tau,\sigma),\pair{11,\eps},\pair{1,\eps})$.
Then, given $\sigma,\tau$ realizing $\ms{W}(s)$ and $\ms{W}(t)$
\begin{align*}
    &F(\sigma,\tau) = 
    \begin{cases}
    \pair{11,\eps} & \text{ if } P(\tau,\sigma)=\eps \qquad\text{ (so }|\sigma|\leq|\tau|\text{)}\\
    \pair{1,\eps} & \text{ if } P(\tau,\sigma)\neq \eps\qquad\text{ (so }|\sigma|>|\tau|\text{)}
    \end{cases}&
\end{align*}
$F$ is a realizing function for the sequent.

\bff{Case 2}: $\ms{W}(s),\ms{W}(t),s\leq t\,\,\To\,\, s\leq \ms{p_W}t, 1\ms{\times} s=1\ms{\times} t$.
Define
\begin{align*}
    &F(\sigma,\tau,\rho) = 
    \begin{cases}
        \pair{1,\eps} & |\sigma| < |\tau|\\
        \pair{11,\eps} & |\sigma|\geq |\tau|
    \end{cases}&
\end{align*}
Whenever $\sigma\rhdd\ms{W}(s)$, $\tau\rhdd\ms{W}(t)$ and $\rho\rhdd c_\leq st = 1$ (i.e., $|\sigma|\leq |\tau|$), $F(\sigma,\tau,\rho)$ realizes the right hand side sequent.
Thus, $F$ is a realizing function for the sequent.
\end{proof}

This concludes the construction of the realizing functions for the axioms of  $\ms{BASIC^+}$, and thus of {\sf posPT} and {\sf mPST}.
\subsection{Realizing functions for the standard rules}\label{sec:other_rules_upper}
Now we must construct realizing functions for when a rule is applied. We start by considering standard rules (i.e., the ones already in {\sf LK}), and deal below with the cases of induction.

\begin{prop}\label{prop:structural_positive}
For each standard rule of $\ms{BASIC^+}$, if the premises are realized by $m\cal{C}$ (resp. $m\cal{PS}$) functions, then so is the conclusion.
\end{prop}
\begin{proof}
The proof is completely analogous to \cite[Theorem $15$]{strahm:03}, so we only give three examples, for the left and right $\vee$ introduction rules and for the cut rule.
For all these rules a case distinction is required, but only on the \textit{size} of the input.

\textbf{Case 1}: Regarding the cut rule, take an instance as
\begin{prooftree}
    \AxiomC{$\Gamma\Rightarrow A,\Delta$}
    \AxiomC{$\Gamma,A\Rightarrow \Delta$}
    \RightLabel{(cut)}
    \BinaryInfC{$\Gamma\To\Delta$}
\end{prooftree}
where $A$ and all formulas in $\Gamma\cup\Delta$ are positive.
Let the premises be realized by $G$ and $H$ in $m\cal{C}$ and define:
\begin{align*}
    &F(\vec{\rho}) = 
    \begin{cases}
        \langle P((G(\vec{\rho}))_0), (G(\vec{\rho}))_1\rangle & \text{ if } |(G(\vec{\rho}))_0|\neq 1\\
        H(\vec{\rho},(G(\vec{\rho}))_1), & \text{ otherwise}
    \end{cases}&
\end{align*}
If $|(G(\vec{\rho}))_0|\neq 1$, which is a positive conditional on length (Proposition \ref{prop:distinction_length}), then $G$ realizes some formula in $\Delta$.
Since the right hand side of $\Gamma\To\Delta$ has one formula less than $\Gamma\Rightarrow A,\Delta$, we may return that same realizer given by $G$, but the pointer to the formula must be reduced by $1$, which is given by applying the predecessor to $(G(\vec{\rho}))_0$, since we give pointers in unary.

If $|(G(\vec{\rho}))_0| = 1$, then $(G(\vec{\rho}))_1$ realizes $A$, so $H(\vec{\rho},(G(\vec{\rho}))_1)$ returns a realizer for $\Delta$.

Thus, $F$ realizes $\Gamma\To\Delta$ and is clearly in $m\cal{C}$ as well.

\smallskip
\noindent \textbf{Case 2}: Regarding the right $\vee$ introduction rule
\begin{prooftree}
    \AxiomC{$\Gamma\Rightarrow A,\Delta$}
    \RightLabel{(right $\vee$ introduction)}
    \UnaryInfC{$\Gamma\To A\vee B,\Delta$}
\end{prooftree}
If the premise is realized by $G\in m\cal{C}$, define  
\begin{align*}
    &F(\vec{\rho}) = 
    \begin{cases}
        G(\vec{\rho}) & \text{ if } |(G(\vec{\rho}))_0|\neq 1\\
        \pair{1,\pair{1,(G(\vec{\rho}))_1}} & \text{ otherwise}
    \end{cases}&
\end{align*}
It is simple to see that $F\in m\cal{C}$ realizes $\Gamma\To A\vee B,\Delta$.

\smallskip
\noindent \textbf{Case 3}: For the left $\vee$ introduction rule
\begin{prooftree}
    \AxiomC{$\Gamma,A\Rightarrow \Delta$}
    \AxiomC{$\Gamma,B\Rightarrow \Delta$}
    \RightLabel{(left $\vee$ introduction)}
    \BinaryInfC{$\Gamma,A\vee B\To\Delta$}
\end{prooftree}
If the premises are realized by $G$ and $H$, respectively, define
\begin{align*}
    &F(\vec{\rho},\sigma) = 
    \begin{cases}
        G(\vec{\rho},(\sigma)_1) & \text{ if } |(\sigma)_0| = 1\\
        H(\vec{\rho},(\sigma)_1), & \text{ otherwise}
    \end{cases}&
\end{align*}
If $|(\sigma)_0| = 1$, $\sigma = \pair{1,\rho_A}$ realizes $A\vee B$ by containing a pointer to $A$ and a realizer for it. Thus, $G(\vec{\rho},(\sigma)_1)$ realizes $\Delta$.
Otherwise, $(\sigma)_0=11$ and $(\sigma)_1$ realizes $B$, so $H(\vec{\rho},(\sigma)_1)$ realizes $\Delta$ as well.
Thus, $F\in m\cal{C}$ realizes the sequent $\Gamma,A\vee B\To\Delta$.
\end{proof}

Now, all that is left is giving an adequate realizing function construction for the two induction axioms introduced.
\subsection{Proof of the upper bound for {\sf posPT}}\label{sec:posP_upper}
We now have all the ingredients to prove the first upper bound.

\begin{prop}\label{prop:induction_realize}
If ${\sf posPT}\vdash\Gamma\To\Delta$ and $\Gamma$ and $\Delta$ contain only positive formulas, there is a $m\cal{C}$ realizing function for the sequent $\Gamma\To\Delta$.
\end{prop}
\begin{proof}
If ${\sf posPT}\vdash\Gamma\To\Delta$, there is a ${\sf posPT}$ derivation of $\Gamma\To\Delta$ where only positive formulas appear (Proposition \ref{prop:positive_posPT}).
Since all axioms of {\sf posPT} have corresponding realizing functions, and new realizing functions can be constructed for each {\sf LK} rule, all that is left to prove is the case where induction is used. That is: whenever the premises of $(\BSI)$ are realized by $m\cal{C}$ functions, so is the conclusion.

Suppose that the sequent $\Gamma,\ms{W}(t)\,\, \To\,\,A(t),\Delta$ was proven with an application of $(\BSI)$ (Definition \ref{def:sequent_style_sigma_induction}) and assume that the three upper sequents are realized by $m\cal{C}$ functions $K$ (for the bounding term), $G$ (for the base case) and $H$ (for the step case).
Construct by {\sf BRN} the following function:
\begin{align*}
    &F(\vec{\rho},\eps) = G(\vec{\rho})&\\
    &F(\vec{\rho},\sigma i) = 
    \begin{cases}
        F(\vec{\rho},\sigma) & |F(\vec{\rho},\sigma)_0| \neq 1\\ 
        K(\vec{\rho},\sigma i) & |K(\vec{\rho},\sigma i)_0| \neq 1\\
        H(\vec{\rho},\sigma,i,(F(\vec{\rho},\sigma))_1) & \text{otherwise}
    \end{cases}&
\end{align*}
The proof that $F$ is polynomially bounded follows the same lines as in \cite[Theorem $15$]{strahm:03}.
For example, the case $H(\vec{\rho},\sigma,i,F(\vec{\rho},\sigma)_1)$ is only called when $|F(\vec{\rho},\sigma)_0| = 1$, meaning that $(F(\vec{\rho},\sigma))_1$ realizes $A$, a $\Sigma_\ms{W}^\ms{b}$ formula, whose realizer is bounded by a function depending on the bounding term $b$ (see \cite{strahm:03} for more details).

Thus, $F\in m\cal{C}$.
By induction it is simple to prove that $F$ realizes the sequent $\Gamma,\ms{W}(t)\,\, \To\,\,A(t),\Delta$. As the proof is similar to that of Proposition \ref{prop:tree_induction_realize}, we only carry out the second one in detail.
\end{proof}

Together with Remark \ref{rmrk:why_realizability_is_upper_bound}, the upper bound follows:

\begin{prop}\label{prop:upper_bound}
$\comp{posPT}\subseteq m\cal{C}$.
\end{prop}
\subsection{Proof of the upper bound for {\sf mPST}}\label{sec:mPSP_upper}
\begin{prop}\label{prop:tree_induction_realize}
If ${\sf mPST}\vdash\Gamma\To\Delta$ and $\Gamma$ and $\Delta$ contain only positive formulas, there is a $m\cal{PS}$ realizing function for the sequent $\Gamma\To\Delta$.
\end{prop}
\begin{proof}
Just as in Proposition \ref{prop:induction_realize}, we only have to construct a realizing function for when $(\BTI)$ is used.
Suppose that the sequent $\Gamma,\ms{W}(s),\ms{W}(t)\,\, \To\,\,A(s,t),\Delta$ was proven with an application of $(\BTI)$ (Definition \ref{def:sequent_style_tree_induction}) and assume that the three upper sequents are realized by $m\cal{PS}$ functions $K,G,H$.
Construct by $\diamond{\sf TR}$ the following function:
\begin{align*}
    &F(\vec{\rho},\eps,\tau) = G(\vec{\rho},\tau)&\\
    &F(\vec{\rho},\sigma i,\tau) = 
    \begin{cases}
        F(\vec{\rho},\sigma,\tau01) & |F(\vec{\rho},\sigma,\tau01)_0| \neq 1\\
        F(\vec{\rho},\sigma,\tau10) & |F(\vec{\rho},\sigma,\tau10)_0| \neq 1\\
        K(\vec{\rho},\sigma i,\tau) & |K(\vec{\rho},\sigma i,\tau)_0| \neq 1\\
        H(\vec{\rho},\sigma,\tau,i,F(\vec{\rho},\sigma,\tau01)_1,F(\vec{\rho},\sigma,\tau10)_1) & \text{otherwise}
    \end{cases}&
\end{align*}

First, we prove by induction on the realizer of $\ms{W}(s)$ that $F$ realizes the sequent. 
Let $\vec{\rho},\sigma,\tau\in\bb{W}$ realize $\Gamma,\ms{W}(s),\ms{W}(t)$.
If $\sigma=\ms{\eps}$, then $F(\vec{\rho},\sigma,\tau) = G(\vec{\rho},\tau)$, which, by assumption, realizes $A(\eps,t),\Delta$.

Now, suppose the result holds for $\sigma$, for all $\tau$ and all terms $s,t$ such that $\sigma\rhdd\ms{W}(s)$ and $\tau\rhdd\ms{W}(t)$, and let $\sigma i\rhdd\ms{W}(s')$. It now suffices to show that $F(\vec{\rho},\sigma i,\tau)$ realizes $A(si,t),\Delta$, which by equality is a realizer of $A(s',t),\Delta$.
By hypothesis, $F(\vec{\rho},\sigma,\tau01)$ and $F(\vec{\rho},\sigma,\tau10)$ realize $A(s,t01),\Delta$ and $A(s,t10),\Delta$, respectively. If $F(\vec{\rho},\sigma i,\tau)$ falls into one of the two if clauses, $F(\vec{\rho},\sigma i,\tau)$ gives realizer for some formula in $\Delta$ (recall that the variable $p$, being replaced with $t01$ or $t10$ is not free in $\Delta$).
Analogously, if $F(\vec{\rho},\sigma i,\tau)$ falls into the third if clause, it gives a realizer for $\Delta$, by assumption that $K$ realizes the totality of the bounding term.

Finally, if the fourth case holds, then $F(\vec{\rho},\sigma,\tau01)_1\rhdd A(s,t01)$ and $F(\vec{\rho},\sigma,\tau10)_1)\rhdd A(s,t10)$, so, by the assumption that $H$ realizes the third upper sequent, $F(\vec{\rho},\sigma i,\tau)$ realizes $A(si,t),\Delta$.

\smallskip

Regarding the complexity of $F$, it is clearly defined by $\diamond{\sf TR}$ from $m\cal{PS}$ functions, so all that is required is providing a suitable upper bound for the size of $F$. Since the output of $H$, $G$ and $K$ are polynomially bounded, this is also simple and follows the same structure as in e.g., \cite{calamai:08} (see also \cite{strahm:10}).
\end{proof}

From here and Remark \ref{rmrk:why_realizability_is_upper_bound}, the upper bound follows:

\begin{prop}\label{prop:upper_bound_mpst}
$\comp{mPST}\subseteq m\cal{PS}$.
\end{prop}
\section{Conclusion}\label{sec:conclusion}
We have introduced two theories {\sf posPT} and {\sf mPST} and shown that $\comp{posPT} = m\cal{C}$ and $\comp{mPST} = m\cal{PS}$.
From here, it follows that \bff{posP} and \bff{mPSPACE} are characterized precisely as the sets whose characteristic function is provably total, respectively, in {\sf posPT} and {\sf mPST}.
As far as I am aware, this is the first proof-theoretic characterization of such monotone complexity classes.
A natural direction for future research is to adapt these theories to characterize other monotone complexity classes (see e.g., \cite{grigni:92}), which have mostly remained unexplored in machine-independent approaches to computational complexity.

Due to the lower bounds of \cite{andreev:85,razborov:85,razborov:85b}, the theories {\sf posPT} and {\sf mPST} are indeed known to be distinct, in the sense that there is a function term which {\sf mPST} can prove to be total which {\sf posPT} cannot. 
Since $(\BTI)$ can trivially simulate $(\BSI)$, it follows that ${\sf posPT} \subsetneq {\sf mPST}$.
On the other hand, a separation of their non-monotone counterparts has only been achieved through higher-order formulas representing oracle Turing machines \cite{antonelli:26,ertel:26}.

The main difficulty with defining such positive theories is that basic syntactical operations (pairing, case distinctions, construction of numerals) are usually not monotone, so one must be very careful about how one defines the simplest objects in the theories.
Our solution was to promote $0$ and $1$ to proper constants (instead of defining them as $s_0\eps$ and $s_1\eps$), satisfying a predicate {\sf B} (for bit), and to define induction axioms as implications of the form $\ms{W}(y)\wedge \ms{B}(i)\wedge A(y) \to A(y\ms{*}i)$. A single formula, where no distinction is made on whether $i=0$ or $i=1$. This means that any distinction on the value of $i$ must be made by the formula $A$ itself.

In Section \ref{sec:pspace_characterization} we showed that \bff{mP} (the class of Boolean functions) is closed under tree recursion, whence, unless $\bff{P}=\bff{PSPACE}$, $\diamond{\sf TR}$ is required to characterize $\bff{mPSPACE}$.
However, the algorithm constructed used a case distinction on a simulation of the step function, so it is not obvious that it can be implemented in \bff{posP}, when $G$ and $H$ are in \bff{posP} as well.
Thus, a question remains: what class is characterized by $[m\cal{I};{\sf COMP},{\sf TR}]$?

Finally, as shown in Section \ref{sec:predicates_not}, the function algebra $m\cal{PS}$, and therefore also {\sf mPST}, can only capture the \bff{LINSPACE}-predictable functions in \bff{mFPSPACE}, which, from the space hierarchy theorem, is a proper subset of \bff{mFPSPACE}.
This separation shows the difficulty in even defining positive models of computation classes. 
The standard model of positive computation is a uniform family of monotone circuits, but once we are interested in circuits computing \textit{functions}, the uniformity condition we impose on a family $\{C_n\}_{n\geq1}$ also places a restriction on how one can calculate, given an input $x\in\{0,1\}^n$, the number of output gates of the circuit $C_n$.

It should be interesting to see whether other candidate characterizations of \bff{posFPSPACE} (e.g., through positive Turing machines \cite{das:18,skapinakis:26b} working in polynomial space) suffer from this same limitation.

\subsubsection*{Acknowledgements}
{\small
This paper benefited greatly from discussions with Melissa Antonelli, Marcel Ertel and Isabel Oitavem. Thank you all.\\
This work was funded by national funds through the FCT – Fundação para a Ciência e a Tecnologia, I.P., under the scope of the projects UIDB/00297/2020 (\url{https://doi.org/10.54499/UIDB/00297/2020}) and UIDP/00297/2020 (\url{https://doi.org/10.54499/UIDP/00297/2020}) (Center for Mathematics and Applications) and the FCT scholarship, reference 2022.10596.BD (\url{https://doi.org/10.54499/2022.10596.BD}).}

\subsubsection*{Declaration of generative AI and AI-assisted technologies in the manuscript preparation process}
{\small 
The author used Vibe (Mistral) and Claude (Anthropic) to review the proofs, by repeatedly applying the prompt ``LaTeX Math Reviewer'' presented in the Appendix.
The errors identified were corrected by the author, who takes full responsibility for the content of the paper.
In an initial draft, Theorem \ref{thm:not_mFPSPACE} was listed as an open problem, which was solved by Claude.}
\newpage
\bibliographystyle{abbrv}
\bibliography{references}
\newpage
\appendix
\section{Appendix: LaTeX Math Reviewer}\label{sec:reviewers}
\begin{lstlisting}
Use this skill to systematically review LaTeX code for mathematical correctness. Follow the 2-step process below.

Workflow

1. Algebraic and Logical Review
    Line-by-Line Analysis: Read each equation, theorem, and proof in the LaTeX document.
        For equations: Verify algebraic manipulations (e.g., expansions, factorizations, integrations). When they are complex use a tool like python, running a program to do the verification.
        For proofs: Check logical flow (e.g., implications, quantifiers, assumptions).

    Tools:
        Use symbolic computation (e.g., via run_typescript with a math library like mathjs or sympy) to validate non-trivial manipulations.
        Flag unclear or unsupported steps for user clarification.

2. Counter-Example Construction
    For every claim, theorem, or corollary in the document:
        Identify the claim's scope (e.g., "For all real numbers x > 0, f(x) > 0").
        Attempt to construct or recall a counter-example where the claim fails.
        If a counter-example exists, note it as a critical error only if it invalidates the result (a typo or minor slip does not qualify). Otherwise note it as a regular error. In both cases suggest fixes.
    Tools:
        Use run_typescript for numerical testing (e.g., plug in edge cases like x = 0, x = -1, or x = infinity).

Output Format

    Every finding must contain, in this order:
        Location: snippet of non-compiled LaTeX code surrounding the place where the error was found and the label of the theorem, proposition, etc.
        Problem: what is wrong and why
        Fix: the corrected LaTeX in a fenced LaTeX code block, ready to copy-paste. If a claim is false, give the repaired statement (e.g., added hypotheses).

    Group findings as:
        Errors: algebraic/logical errors.
        Counter-Examples: claims that fail.
        
    After the grouped findings, include an Error Overview list naming every error found, ordered into three categories:
        Easy to fix: typos, sign slips, small algebraic slips with an obvious correction.
        Medium/hard to fix: errors requiring substantial rewriting, added hypotheses, or partial reproof.
        No fix seen / wrong: claims invalidated by counter-examples, false results without an evident repair.
        
    Each entry names the error by its theorem/equation label and a short name (e.g., "Theorem 2: sign error in inequality").

Tools to Use:
    run_typescript: For symbolic/numerical validation.
    web_search: For literature validation (prioritize published papers or textbooks).
    read_file: To read the LaTeX file if provided as a file.

Notes
    Scope: Focus on mathematical correctness, not LaTeX syntax (unless syntax errors affect meaning).
    Assumptions: Document any implicit assumptions.
    User Clarification: Ask for context if the document uses non-standard notation or definitions.
\end{lstlisting}

\end{document}